%% file: main.tex
\documentclass[
reprint,
superscriptaddress,
amsmath,amssymb,
aps,
pra,
longbibliography,
]{revtex4-2}
\usepackage{float}
\usepackage{xcolor}
\usepackage{comment}
\usepackage{graphicx}
\usepackage{dcolumn}
\usepackage{bm}
\definecolor{goodblue}{RGB}{13,71,160}

\usepackage{dsfont}

\usepackage{siunitx}

\graphicspath{{figures/}}

\usepackage{hyperref}

\hypersetup{
	colorlinks=true,
	linkcolor=goodblue,
	urlcolor=goodblue,
	citecolor=goodblue
}

\usepackage{graphicx, nicefrac}  
\usepackage{dcolumn}   
\usepackage{bm}        
\usepackage{amssymb}   
\usepackage{amsmath}

\usepackage{physics}
\usepackage{tabularx} 
\usepackage{xspace}
\usepackage{braket}
\usepackage{color}
\usepackage{setspace}
\usepackage{mdframed}
\usepackage{framed}
\usepackage{multirow}
\usepackage{setspace}
\usepackage[export]{adjustbox}
\usepackage{varwidth}
\usepackage{float}
\usepackage{siunitx}
\usepackage{lipsum}
\usepackage[version=3]{mhchem}
\usepackage{physics}

\usepackage{textcomp}

\usepackage{lipsum}  

\definecolor{oapurple}{rgb}{0.5,0,0.5}

\begin{document}

\preprint{APS/123-QED}

\title{Noise-activated switching between chaotic attractors in a Kerr parametric oscillator}

\author{Vincent Dumont}
\thanks{vincent.dumont@csem.ch}
\affiliation{Laboratory for Solid State Physics, ETH Z\"{u}rich, CH-8093 Z\"urich, Switzerland}
\affiliation{Quantum Center, ETH Zurich, CH-8093 Zurich, Switzerland}
\affiliation{Swiss Center for Electronics and Microtechnology (CSEM), 2000 Neuch\^atel, Switzerland.}
\author{Orjan Ameye}
\affiliation{Department of Physics, University of Konstanz, D-78457 Konstanz, Germany}
\author{Gabriel Margiani}
\affiliation{Laboratory for Solid State Physics, ETH Z\"{u}rich, CH-8093 Z\"urich, Switzerland}
\affiliation{Quantum Center, ETH Zurich, CH-8093 Zurich, Switzerland}
\author{Oded Zilberberg}
\affiliation{Department of Physics, University of Konstanz, D-78457 Konstanz, Germany}
\author{Alexander Eichler}
\affiliation{Laboratory for Solid State Physics, ETH Z\"{u}rich, CH-8093 Z\"urich, Switzerland}
\affiliation{Quantum Center, ETH Zurich, CH-8093 Zurich, Switzerland}

\date{\today}

\begin{abstract}
Chaos is ubiquitous in nonlinear systems far from equilibrium, from climate dynamics to neural networks. When multiple chaotic attractors coexist, fluctuations can induce transitions between them. Whether such transitions follow reproducible pathways despite the unpredictability of the underlying dynamics remains challenging to establish experimentally. Here, we investigate noise-induced switching in a microelectromechanical chaotic Kerr parametric oscillator (KPO). The parametric drive takes the two symmetry-related phase states through a period-doubling cascade to chaos. By varying the applied noise and modulation independently, we resolve a strong noise dependence of the switching rate that weakens as the attractors approach merging. The dwell-time distribution exhibits pronounced peaks at multiples of the modulation period beneath an approximately exponential envelope. Strikingly, despite the chaotic motion within each attractor, transition trajectories concentrate within a narrow escape channel consistent with minimum-action calculations. These results reveal how the interplay of chaos and fluctuations gives rise to reproducible transition pathways, opening an experimental route to understanding and controlling transitions between chaotic states.
\end{abstract}

\maketitle

\textit{Introduction.---} The Kerr parametric oscillator (KPO) is a nonlinear resonator whose stiffness is modulated near twice its natural frequency~\cite{DykmanBook,Eichler_Zilberberg_book,bachtold2022mesoscopic}.
The KPO is one of the simplest driven systems with coexisting stable states; above a certain stiffness modulation threshold, it oscillates in one of two `phase states' of equal amplitude and opposite phase. Networks of coupled KPOs possess rich collective  
dynamics~\cite{Dykman_2018,Bello_2019,Strinati2019,ameye2025, Heugel_2022,goto2021chaos, heugel2023role, mestre2025network}. Using the phase states of these networks has also been proposed as a resource for analog computing~\cite{Mahboob_2016,Goto_2016,Okawachi_2020,yamamoto2020coherent,Heugel_2022}. In the presence of noise, a KPO can switch between its two phase states~\cite{dykman1979theory,Dykman_1998,bachtold2022mesoscopic, Margiani_2023, margiani2021fluctuating} and thus
 KPO networks can emulate the Boltzmann distribution of complex potential landscapes~\cite{Ackley_1985,Goto_2018,Boehm2025,Margiani2025}. In addition, these systems can break detailed balance in a controlled way, opening up the possibility of neural networks that encode information in probability currents~\cite{Han_2024}.

\begin{figure}[t]
	\centering
	\includegraphics[width=0.9\columnwidth]{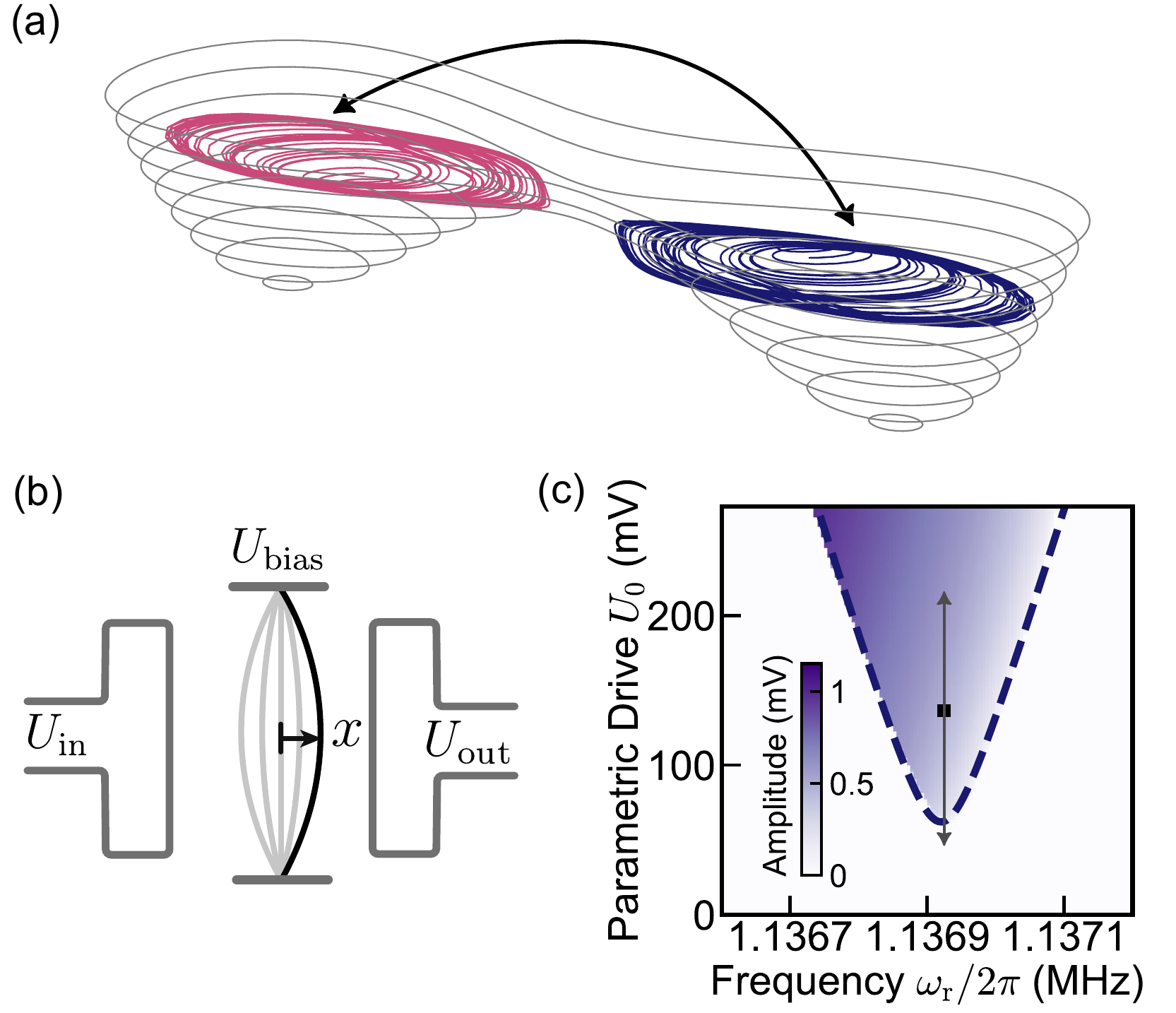}
	\caption{Activated switching between chaotic states of a microelectromechanical KPO due to the modulation of its parametric drive amplitude. (a)~Modulating the parametric drive amplitude of the KPO creates chaotic states rotating around the parametric phase states. The KPO can switch between these states due to noise-activated switching. 
     (b)~In our experiment, a doubly-clamped beam is biased with voltage $U_\mathrm{bias}$ and actuated capacitively by sending a voltage $U_\mathrm{in}$.  (c)~Measured parametric response of our KPO device. We send a voltage $U_\mathrm{in}(2\omega_\mathrm{r} )$ to the left electrode and read out the generated voltage $U_\mathrm{out}(\omega_\mathrm{r} )\propto x(\omega_\mathrm{r})$ on the right electrode. }
	\label{Fig:1} 
\end{figure}

\begin{figure*}[t]
	\centering
	\includegraphics[width=0.95\textwidth]{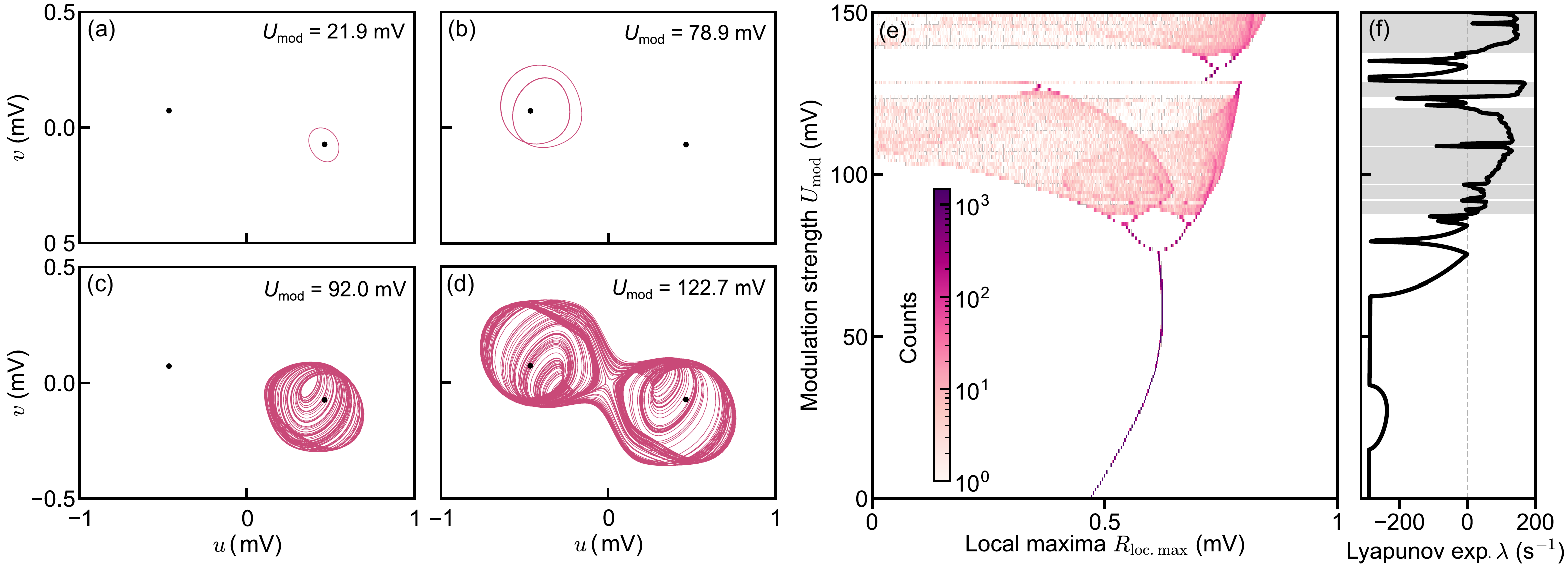}
	\caption{Period doubling route to chaos. Dynamics of our KPO subject to parametric driving at frequency $2\omega_\mathrm{r}/2\pi =\SI{2.27385}{\mega\hertz}$ and strength $U_\mathrm{0}  =\SI{136.4}{\milli\volt}$. The parametric drive amplitude is modulated at frequency $\omega_\mathrm{mod}/2\pi =\SI{155}{\hertz}$. (a)~Phase-space trajectories when the parametric drive is modulated with an amplitude $U_\mathrm{mod}  = \SI{21.9}{\milli\volt}$. The measurement is repeated for different modulation strength, namely (b)~$U_\mathrm{mod} = \SI{78.9}{\milli\volt}$, (c)~$U_\mathrm{mod}  = \SI{92.0}{\milli\volt}$, and (d)~$U_\mathrm{mod} = \SI{122.7}{\milli\volt}$. The period of the oscillation doubles from panel (a) to (b). A chaotic attractor appear in panel (c), and the symmetry of the resonator motion around the origin gets restored in panel (d) due to the merging crisis. The dots indicate the two out-of-equilibrium steady states (i.e. fixed points) of the system when  $U_\mathrm{mod}=0$.  (e)~Bifurcation diagram obtained with the local maxima in amplitude $R_\mathrm{loc. max}$ of $R(t)$  and plotting their occurrence as a function of $U_\mathrm{mod}$. (f)~Largest Lyapunov exponent $\lambda$ extracted from numerical simulations. The gray regions indicate $\lambda>0$, corresponding to chaotic motion.}
	\label{Fig:2} 
\end{figure*}

For a particle in a static (i.e. undriven) double well potential, the noise-activated switching rate follows an exponential dependence and obeys the Arrhenius law, with an exponent set by the barrier height~\cite{Hanggi_1990}. Driven-dissipative systems with multiple oscillation states, such as KPOs, retain this exponential scaling, but the barrier is replaced by the action along the most probable escape path~\cite{FreidlinWentzell2012,Dykman_1998, chan2008pre}. Switching between phase states has been observed experimentally both in a single KPO~\cite{chan2008paths, margiani2021fluctuating} and in KPO networks~\cite{ Margiani_2023,Alvarez_2024,Heugel_2022}, and led to the observation of a nonequilibrium Kramers turnover~\cite{boness2026nonequilibrium}. Recently, it was shown that these phase states can be engineered to turn into limit cycles through level attraction~\cite{Fu2025sideband,Skulte2024realizing}. For two coexisting limit cycles, the switching was observed to still follow an Arrhenius law, as predicted by large-deviation theory~\cite{margiani2026activated}.

When driven sufficiently hard, nonlinear resonators no longer settle onto a fixed point or limit cycle but instead move chaotically~\cite{karabalin2009chaos, demartini2007chaos, defoort2021chaos, houri2020generic, madiot2022random, navarro2017chaos}. This chaotic motion is bounded locally by the basin of attraction of the chaotic attractor. This boundary separates the chaotic motion from other coexisting attractors~\cite{grebogi1987chaos}.  Even in the absence of fluctuations, the system explores an extended region of phase space and can approach the basins of attraction of other attractors~\cite{grebogi1987chaos}. As a control parameter is varied, the chaotic attractors can eventually merge their  basin of attraction through a `crisis'~\cite{Grebogi1982, Grebogi1983}, as observed experimentally in nonlinear electronic circuits~\cite{reisner1995attractor,stemler2007stochastic,Sommerer1991theory}, optical systems~\cite{Kitano1984} and micromechanical resonators~\cite{shachar2026local}. Before this crisis, fluctuations can induce transitions between the coexisting chaotic attractors~\cite{korneta2006experimental,Sommerer1991experiment}. Despite the intrinsic unpredictability of chaotic motion, theoretical studies have shown that noise-induced escape from chaotic attractors can occur along well-defined, most probable escape paths~\cite{silchenko2003fluctuational,kraut2004escaping}. Experimentally resolving both the statistics and the pathways of such transitions, however, remains challenging. Far below the crisis, weak fluctuations rarely induce a switch. Moving closer increases the number of observable events, but also reduces the fluctuation needed for escape. The range of noise strengths that probes rare activation therefore shrinks as the attractors approach merging.

In this work, we create two chaotic attractors in a micromechanical KPO with a high quality factor, and observe noise-induced switching between them, as illustrated in Fig.~\ref{Fig:1}(a). We engineer chaotic states by adding an amplitude modulation to the parametric drive~\cite{Belardinelli2026quasiperiodicity}, creating a period-doubling route to chaos. We vary the added noise as the attractors approach merging and observe a crossover from steeply noise-dependent switching rates to rates that persist at low applied noise. The dwell times cluster near integer multiples of the modulation period beneath an approximately exponential envelope. Finally, even though the motion within each attractor never repeats, we measure that switching paths pass through two narrow channels between the attractors, an effect captured by theoretical predictions. These findings provide insight into how deterministic chaos and stochastic fluctuations together govern rare transitions in complex systems far from equilibrium.

\textit{Basic characterization \& modeling.---} We use a doubly-clamped tuning fork microelectromechanical resonator device, see Fig.~\ref{Fig:1}(b)~\cite{agarwal2008study}. The mechanical resonator is conducting and biased with a static voltage $U_\mathrm{bias}=\SI{34.2}{\volt}$. Applying an oscillating voltage $U_\mathrm{in}$ to a nearby electrode generates a force on the resonator. The resulting motion $x$ of the resonator, in turn, creates a voltage $U_\mathrm{out}\propto x$ on a second electrode. In the following, we ignore the proportionality constant and define $x\equiv U_\mathrm{out}$ for simplicity~\cite{Nosan_2019}. We drive and measure the resonator with a lock-in amplifier.

In our experiment, we subject our resonator to a parametric drive at frequency $2 \omega_\mathrm{r}$ with amplitude $\lambda(t)$. We modulate the amplitude of the parametric drive 
\begin{align}
\lambda(t)=[U_0+U_\mathrm{mod}\cos(\omega_\mathrm{mod}t)]/C,
\end{align}
where $C=\SI{417(1)}{\volt}$ is the conversion factor translating the parametric voltage we apply to the unitless parametric drive $\lambda$. We model our system as~\cite{Eichler_Zilberberg_book, bachtold2022mesoscopic}
\begin{equation}\label{eq:EOM}
    \ddot{x} + \omega_0^2[1-\lambda(t) \cos(2\omega_\mathrm{r} t) ] x +\Gamma \dot{x}+    \beta x^3+ \chi x^2 \dot x=  \xi(t),
\end{equation}
with dots indicating derivatives with respect to time $t$. The white force noise $\xi$, which follows $\langle\xi(t)\xi(t')\rangle=2D\,\delta(t-t')$, is generated by adding a white voltage noise with standard deviation $\sigma_V$ to the drive such that $D=B\sigma_V^2$, with $B=\SI{3.0e9}{s^{-3}} $. The resonator has a natural frequency
$\omega_0/2\pi = \SI{1.1369262(2) }{\mega\hertz}$, an energy decay rate $\Gamma/2\pi = \SI{84.4(5)}{\hertz}$ yielding a quality factor $Q \equiv \omega_0/\Gamma = \SI{13.47(7)e3}{}$, a Duffing nonlinearity $\beta =  \SI{-4.475(3)e16}{\volt^{-2}\second^{-2}}$, and a weak nonlinear damping $\chi=\SI{4.2e8}{\volt^{-2}\second^{-1}}$~\cite{Supplement}.

We track the motion of our oscillator by measuring the rotating-frame (i.e. demodulated) quadratures $u$ and $v$ at frequency $\omega_\mathrm{r}$, defined by $x(t) = u \cos(\omega_\mathrm{r} t) - v\sin(\omega_\mathrm{r} t)$, which evolve on the slow time scale $\gtrsim \Gamma^{-1}$~\cite{Eichler_Zilberberg_book}. Averaging Eq.~\eqref{eq:EOM} over the fast carrier oscillation yields the dimensionless slow flow equation~\cite{Supplement}, 
\begin{equation}\label{eq:slowflow}
    \dot A=-\bigl(\tfrac{\gamma}{2}+i\Delta\bigr)A-\tfrac{i}{4}\lambda(\tau)A^{*}-(i\kappa+\nu)|A|^{2}A+\tfrac{\sigma}{2}\eta\,,
\end{equation}
where $A\equiv(u+iv)/(2x_0)$ is the complex amplitude scaled by $x_0=\omega_0/\sqrt{|\beta|}$,  $\gamma\equiv \Gamma/\omega_0$ is the dimensionless damping, $\Delta\equiv (\omega_\mathrm{r}^2-\omega_0^2)/(2\omega_\mathrm{r}\omega_0)$ is the drive detuning,  $\kappa\equiv-\tfrac{3}{2}\,\mathrm{sign}(\beta)$ is the Kerr nonlinearity, and $\nu=\chi\omega_0/2|\beta|$ is the nonlinear damping. The noise $ \eta \equiv - i \xi  e^{-i\omega_\mathrm{r} t}/ (\sqrt{D \omega_0})$ has strength $\sigma^2\equiv \sigma_V^2B |\beta|/ (\omega_\mathrm{r}^2 \omega_0^3) $. The dots now denote derivatives with respect to $\tau=\omega_0 t$, and the parametric drive becomes $\lambda(\tau)=[U_0+U_\mathrm{mod}\cos(\omega_\mathrm{mod}\tau/\omega_0)]/C$.

At $U_\mathrm{mod}=0$ and $\eta=0$, Eq.~\eqref{eq:slowflow} is a time-independent flow whose fixed points are set by the static drive $\lambda=U_0/C$. Below the threshold $\lambda_\mathrm{th}=2/Q$, the resonator stays around $A=0$. At zero detuning $\Delta = 0$ and above this threshold, $\lambda >\lambda_\mathrm{th}$, the origin turns into a saddle, and two stable phase states appear at $\pm A_*$, which oscillate at $\omega_\mathrm{r}$ with opposite phases in the laboratory frame. In order to experimentally determine $\lambda_\mathrm{th}(\omega_\mathrm{r})$, we sweep $U_\mathrm{in}(t) = U_0\cos(2\omega_\mathrm{r}t)$ from low to high frequency $\omega_\mathrm{r}$ with a fixed amplitude $U_0\propto \lambda$ and measure the amplitude response $R = \sqrt{u^2 + v^2}$ at $\omega_\mathrm{r}$, see Fig.~\ref{Fig:1}(c). By repeating this measurement for various values of $U_\mathrm{0}$, we obtain the characteristic `Arnold tongue' of the KPO. From the apex of the Arnold tongue, we obtain the parameteric voltage threshold $U_{\mathrm{th}}= \SI{62.0(4)}{\milli\volt}$ and thus $C=U_\mathrm{th}Q/2\approx\SI{417}{\volt}$~\cite{Dumont_2024,Supplement}. For the rest of this paper, we set the parametric drive at frequency $2\omega_\mathrm{r}= \SI{2.27385}{\mega\hertz}$ with amplitude $U_0 = \SI{136.4}{\milli\volt}$, see black square in Fig.~\ref{Fig:1}(c). 

\textit{Period doubling route to chaos.---} We now modulate the amplitude of this parametric drive at frequency $\omega_\mathrm{mod}/2\pi = \SI{155}{\hertz}$ with strength $U_\mathrm{mod}$. 
The measured motion changes qualitatively with $U_\mathrm{mod}$, see Fig.~\ref{Fig:2}(a)-(d). Note that the symmetry breaking of the oscillator is spontaneous, such that consecutive measurements in Fig.~\ref{Fig:2} can start from either of the two phase states.  For a small modulation $U_\mathrm{mod}>0$, the system undergoes periodic motion around one of the two phase states at $\omega_\mathrm{mod}$, see Fig.~\ref{Fig:2}(a). As we increase $U_\mathrm{mod}$, the trajectories closes only after two modulation periods, see Fig.~\ref{Fig:2}(b).  Increasing $U_\mathrm{mod}$, the period doubles again and again until the system follows no recognizable periodicity around the phase state, and the motion becomes chaotic around an attractor, see Fig.~\ref{Fig:2}(c).

The effect of modulating the parametric drive can be understood by linearizing Eq.~\eqref{eq:slowflow} around a phase state. There, fluctuations around the state have a resonance frequency $\omega_*/2\pi\approx\SI{164}{\hertz}$~\cite{Supplement}. The modulation of the drive at $\omega_\mathrm{mod}/2\pi=\SI{155}{\hertz}$ thus drives the states nearly resonantly. The modulation is neither slow enough for the phase states to follow adiabatically nor fast enough to average out~\cite{catalini2025slow,kumar2026dynamical,wattjes2026nonadiabatic}.  Each phase state therefore follows a forced orbit with frequency $\omega_f$ whose size grows with $U_\mathrm{mod}$. As the orbit grows, the Kerr softening lowers the effective phase state frequency $\omega_f$. Once $\omega_f$ approaches half the modulation frequency and the modulated stiffness overcomes the damping, the modulation amplifies the motion of the phase state parametrically, and the system responds at half the modulation period~\cite{Belardinelli2026quasiperiodicity}: the system undergoes a period-doubling bifurcation, see Fig.~\ref{Fig:2}(b). The doubled orbit breaks the time-translation symmetry of the modulation, so its two branches, shifted by one modulation period, act as secondary phase states~\cite{Supplement}. This is the same mechanism that created the phase states, now acting on their excitation at $2\omega_f$ instead of on the resonator at $2\omega_\mathrm{r}$. Each doubled orbit loses stability in an analogous way at larger $U_\mathrm{mod}$, so the doublings repeat and accumulate in a Feigenbaum cascade~\cite{Feigenbaum1978,Guckenheimer_Holmes,Supplement}. The resulting aperiodic dynamics is governed by phase-space stretching and folding, where the parametric drive stretches trajectories while the Kerr nonlinearity shears and folds them back onto the attractor~\cite{Supplement}. Upon further increasing $U_\mathrm{mod}$, the system undergoes a merging crisis and the chaotic motion spans both halves of phase space~\cite{Grebogi1982,grebogi1987critical}, see Fig.~\ref{Fig:2}(d). Here, even when there is no noise applied, the system dwells around one phase state for finite time, crosses the separatrix between the phase states, and  then dwells around the other until the next crossing.

In order to investigate the route to chaos and the various chaotic attractors in a systematic way, we measure the bifurcation as a function of modulation strength, see Fig.~\ref{Fig:2}(e). We measure time traces of the amplitude of motion $R$ for multiple $U_\mathrm{mod}$. For each time trace, we record the distribution of the local maxima $R_\mathrm{loc. max}$, and we plot it as a function of modulation strength, obtaining a bifurcation map. The doubling of the $R_\mathrm{loc. max}$ branches correspond to the period doubling of the oscillator motion, and the broad distribution in $R_\mathrm{loc. max}$ to the chaotic motion. The first period doubling occurs at $U_\mathrm{mod}\approx\SI{76}{\milli\volt}$, the second period doubling at $U_\mathrm{mod}\approx\SI{84}{\milli\volt}$, and further doublings follow at ever shorter intervals, forming a period-doubling cascade~\cite{Linsay1981,houri2020generic,defoort2021chaos}, and accumulate  at the Feigenbaum point, $U_\mathrm{mod}\approx\SI{87}{\milli\volt}$, where the chaotic dynamic starts. These values all agree within $\SI{1}{\milli\volt}$ of the numerical simulations using a nonlinear damping value $\nu\approx0.0338$ and a detuning $(\omega_\mathrm{r}-\omega_0)/2\pi\approx\SI{-2.31}{\hertz}$ as fit parameters~\cite{Supplement}. Beyond the Feigenbaum point, the largest Lyapunov exponent $\lambda$ becomes positive. The Lyapunov exponent is the mean exponential rate at which neighboring trajectories separate and, when it turns positive, each phase state grows into a chaotic attractor. We obtain $\lambda$ numerically from our model, see Fig.~\ref{Fig:2}(f)~\cite{strogatz2024nonlinear,Supplement}, in good agreement with our measurements. The measured power spectral densities record the same bifurcations and confirm the period doubling~\cite{Supplement}.

\begin{figure}[!t]
	\centering
	\includegraphics[width=0.95
    \columnwidth]{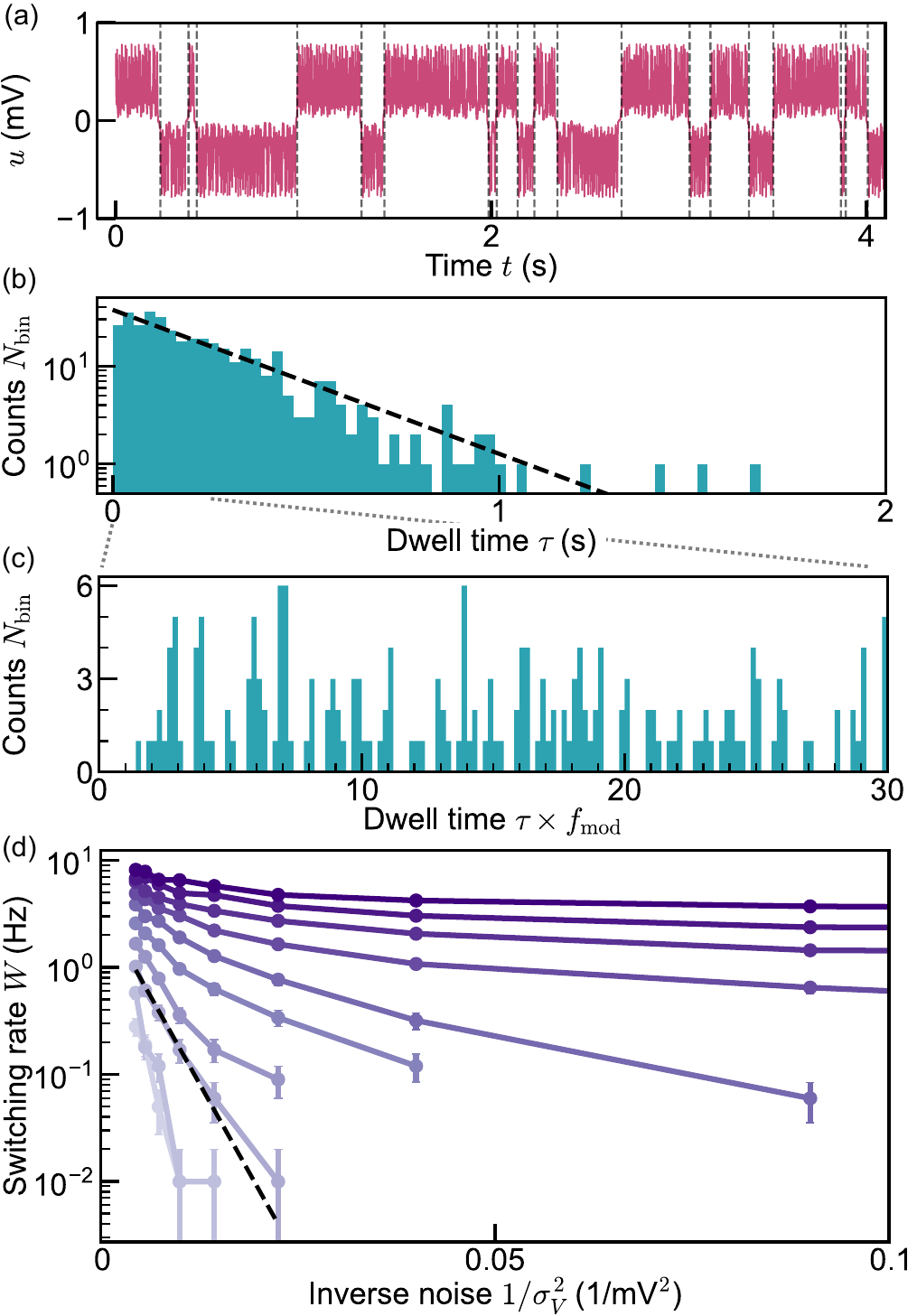}
	\caption{Noise-activated switching between chaotic attractors. (a)~A 4.1-second time trace of the quadrature $u(t)$, with modulation strength $U_\mathrm{mod} = \SI{112.8}{\milli\volt}$ and added white noise with standard deviation $\sigma_V = \SI{15}{\milli\volt}$, over a \SI{30}{\mega\hertz} bandwidth, equivalent to an applied voltage noise PSD $\sqrt{S_V} \approx \SI{3}{\micro\volt/\sqrt{\hertz}}$. The vertical dashed lines indicate switching  events. (b)~Histogram of  dwell time $\tau$ in each attractor for a $\SI{100}{\second}$-long time trace. Fitting an exponential distribution  $N_\mathrm{bin}=N_0e^{-W\tau}$ to the data (dashed line), we obtain  mean switching rate $W = \SI{3.4(2)}{s^{-1}}$, and scaling constant $N_0 = \SI{38(1)}{}$. (c)~Zoom-in on the histogram for the first $\tau  \approx\SI{0.2}{\second}$. Dwell times cluster near integer multiples of the modulation period. (d)~Switching rate $W=N/T$ as a function of the inverse noise strength $1/\sigma_\mathrm{V}^2$. Modulation depth increases linearly from \SI{110.0}{mV} to \SI{115.0}{mV} from light to dark purple. The lines are a guide to the eye and the error bars are the error on the mean. The dashed line is an exponential fit $U_\mathrm{mod} = \SI{111.1}{\milli\volt}$ using $W= W_0 e^{-S/\sigma_V^2}$, with $W_0=\SI{3.6(8)}{\hertz}$ and $S=\SI{300(30)}{\milli\volt^2}$, showing that far from the crisis, the switching rate is nearly exponential in $1/\sigma_V^2$.}
	\label{Fig:3} 
\end{figure}

\textit{Switching between attractors.---} 
To study switching between the coexisting chaotic attractors,  we operate our experiment at $U_\mathrm{mod} = \SI{112.8}{\milli\volt}$, just below the crisis. There, we add white noise which acts as an effective bath and induces switching between the two chaotic attractors at irregular times, see Fig.~\ref{Fig:3}(a). From $N$ switches in a trace of duration $T=\SI{100}{\second}$, we obtain the switching rate $W=N/T=\SI{3.9(3)}{\per\second}$, corresponding to an average dwell time $\tau \approx \SI{0.26}{\second}$ (roughly 40 modulation periods). Over long timescales, the distribution of the dwell times is approximately exponential with a fitted switching rate $W\approx\SI{3.4(2)}{s^{-1}}$, as expected for rare, memoryless escapes, see Fig.~\ref{Fig:3}(b). However, zooming in on the distribution, we see peaks near multiples of $1/f_\mathrm{mod}\equiv 2\pi/\omega_\mathrm{mod}$, see Fig.~\ref{Fig:3}(c). The peak spacing suggests that escape is favored during a recurring window of the drive cycle~\cite{korneta2006experimental}.

We further investigate the switching rate as a function of $U_\mathrm{mod}$ and noise strength $\sigma_V^2$, see Fig.~\ref{Fig:3}(d). Over the finite measurement interval, the switching rate $W$ drops below our detection limit ($1/T= \SI{10}{\milli\hertz}$) for small noise with modulation $U_\mathrm{mod}\leq\SI{112.8}{mV}$. Above this threshold, the switching rate $W$ approaches a finite value that does not depend on the noise strength $\sigma_V^2$. This finite switching rate at small $\sigma_V^2$ is consistent with switching driven by the chaotic motion itself above the crisis. Below the crisis, the low-noise dependence is consistent with Arrhenius-like activation, i.e. exponential in $1/\sigma_V^2$. At larger noise, we see deviations from exponential dependence as the switching rate rapidly increases, indicating a breakdown of the Arrhenius law, in agreement with our numerical simulations~\cite{Supplement}. Beyond merging, the KPO can stochastically switches between the two lobes of the chaotic attractor and also does not follow an Arrhenius law, as expected for a noise-induced crisis~\cite{Sommerer1991theory}.

\begin{figure}[t]
	\centering
	\includegraphics[width=0.95\columnwidth]{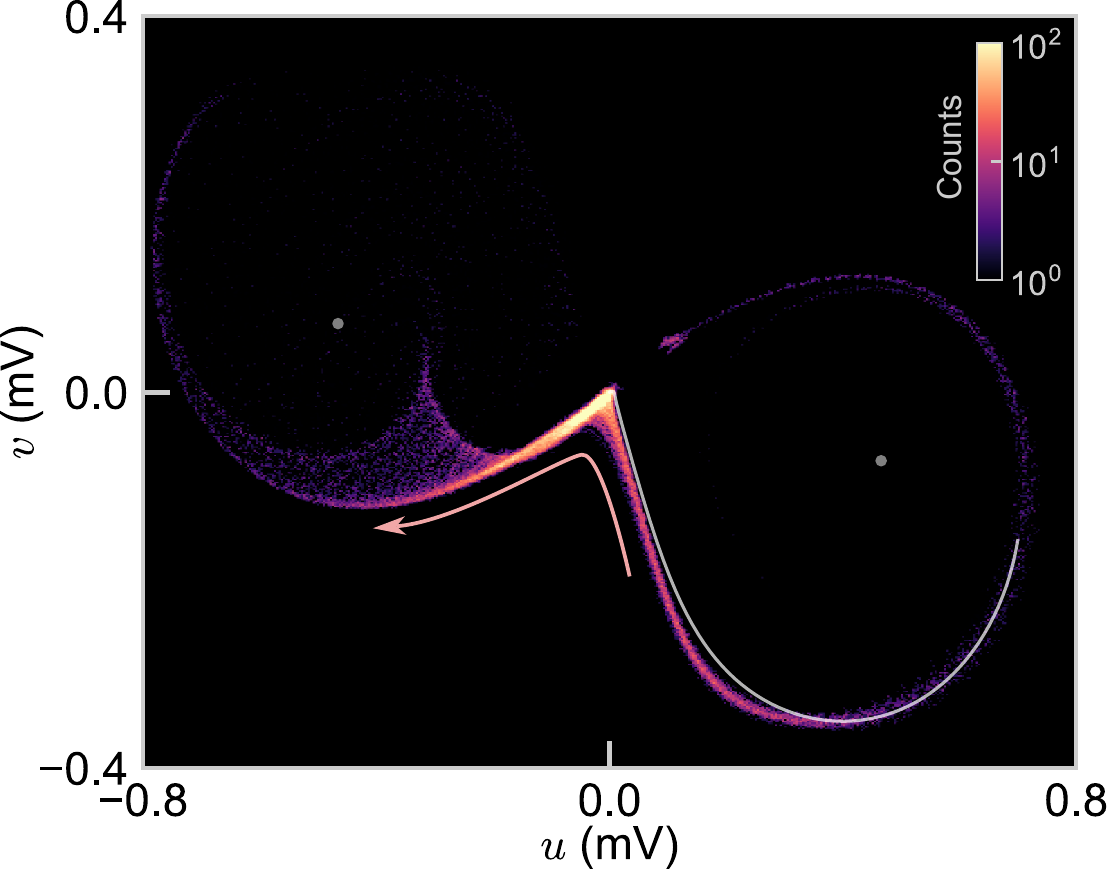}
	\caption{Density of trajectories for switches from the right to the left attractor. We combine 639 switching events from $\approx \SI{12}{\milli\second}$ before to $\approx\SI{7}{\milli\second}$ after each switch for added noise amplitudes up to to $\sigma_V = \SI{15}{\milli\volt}$, with modulation strength $U_\mathrm{mod} = \SI{112.8}{\milli\volt}$.  The white line indicates the predicted most probable escape path from large deviation theory~\cite{Supplement}. The two phase states are indicated by grey dots. The system switches between the chaotic attractor via a well identifiable pathway, following the direction of the pink arrow.}  
	\label{Fig:4} 
\end{figure}

\textit{Narrow escape paths.---} To locate the possible escape paths in phase space, we plot all the trajectories of switching events from the right to the left attractor, see Fig.~\ref{Fig:4}. The resulting density peaks near the saddle point at the origin, i.e., every switch passes close to this saddle. Away from the saddle, the trajectories concentrate in one narrow channel following the pink arrow. Incoming trajectories thus approach the saddle along a faint, narrow channel before exiting along a bright funnel~\cite{Khovanov2000}.  Hence, despite the chaotic motion within each attractor, the switching follows a well-defined path, similar to the switching path found in unmodulated KPOs~\cite{chan2008paths,chan2008pre}. 

This narrow channel is also predicted by our model, cf. Eq.~\eqref{eq:slowflow}. We perform numerical simulations and  compute the minimum Freidlin--Wentzell action $\min S_\mathrm{FW}$  of a path from the attractor to the saddle~\cite{FreidlinWentzell2012,GrafkeVandenEijnden2019,tuquero2026noise,Dykman_1998,Lehmann2000,Supplement}.  The chaotic motion along the attractor costs no action, and therefore the minimization runs over all starting points on the attractor. We use the path minimizing the action, the instanton, as an estimate of the escape route. The exponential law $W\propto e^{-\min S_\mathrm{FW}/\sigma^2}$ holds strictly for the limit of vanishing noise strength $\sigma\to 0$ below the crisis, where the switching rate $W$ vanishes. We find that the most probable escape path of our model follows the deterministic flow of the system towards the saddle~\cite{Supplement}. After the crossing, the strong damping along the stable direction of the saddle collapses all switching trajectories onto the unstable direction, and these trajectories form the bright outgoing branch.  This narrow channel indicates that it could be possible to model our switching events with a large-deviation approach, as was used to understand phase-state switching in the unmodulated KPO~\cite{Dykman_1998,chan2008paths,chan2008pre,DykmanBook,boness2026nonequilibrium} and the narrow channel between coexisting limit cycles~\cite{margiani2026activated}.

\textit{Outlook.---} We have investigated switching between chaotic states in an amplitude-modulated KPO. The modulation generates a period-doubling route to chaos, while controlled added noise  generates transitions between two chaotic states. The dwell-time distribution combines an approximately exponential envelope with peaks separated by the modulation period, showing that switching is concentrated within recurring temporal windows. The transition trajectories occupy a narrow channel in the rotating-frame phase space. Together, these observations resolve both the timing and geometry of transitions in a system with chaotic dynamics. Our independent control of the modulation and noise in a high quality factor oscillator provides an experimental basis for testing optimal-path descriptions, comparing noise-induced escapes with crisis-induced intermittency, and investigating targeted control of transitions between chaotic states.

\textit{Acknowledgements.---} We acknowledge funding from the Swiss National Science Foundation (SNSF) through the Sinergia Grant No.~CRSII5\_206008/1. The Konstanz team acknowledges  funding from the Deutsche Forschungsgemeinschaft (DFG) via project numbers 449653034 (Heisenberg), 425217212 (SFB1432), 521530974 (FOR5688), 545605411 (ANR).
V.D. acknowledges support 
from the ETH Zurich Postdoctoral Fellowship Grant No.
23-1 FEL-023 and the Swiss National Science Foundation
(SNSF) Postdoctoral Fellowship Grant 217118.  We thank N. E. Bousse
and T. W. Kenny for providing the MEMS device. We acknowledge the use of Claude Opus, ChatGPT Sol and ChatGPT Astra to assist with analytical derivations and with code writing for numerical simulations and data analysis, and to improve the manuscript. All the outputs have been independently verified by us.

\input{main.bbl}
\clearpage
\onecolumngrid

\renewcommand{\thepage}{S\arabic{page}}  
\renewcommand{\thesection}{S\arabic{section}}   
\renewcommand{\thetable}{S\arabic{table}}   
\renewcommand{\thefigure}{S\arabic{figure}}
\renewcommand{\theequation}{S\arabic{equation}}
\setcounter{figure}{0}
\setcounter{table}{0}
\setcounter{equation}{0}
\setcounter{page}{1}

\begin{center}
  {\Large\bfseries Supplementary Material}
\end{center}

We first present the experimental setup and the characterization of the device parameters in Sec.~\ref{sec:exp_setup}. Then, we discuss the theoretical framework and numerical simulations of the amplitude-modulated Kerr parametric oscillator (KPO) in Sec.~\ref{sec:theory}. We show how this modulation leads to period doubling and chaos in Sec.~\ref{sec:flip}, and a merging crisis in Sec.~\ref{sec:chaos}. Finally, we present the numerical simulations of noise-activated switching in Sec.~\ref{sec:switching}.

\section{Experimental setup and device characterization}\label{sec:exp_setup}

The parametric drive tone and its modulation are generated with a Zurich Instruments MFLI lock-in amplifier and its ``MF-MOD AM/FM Modulation'' option. We generate the white noise with a function generator (Siglent SDG 1032X) with a nominal bandwidth of $\SI{30}{\mega\hertz}$. The output of the function generator goes to the auxiliary input of the lock-in amplifier. This noise is then added to the output of the lock-in, together with the amplitude-modulated parametric drive tone. The output of the lock-in is then amplified by \SI{36}{\decibel} (Mini-Circuits ZX60-100VH+), attenuated by \SI{10}{\decibel} (Mini-Circuits VAT-10A+), and low-pass filtered at \SI{5}{\mega\hertz} (SLP-5+). We report all voltages before amplification. The voltage generated by the device motion is read out by the same lock-in amplifier and is demodulated to access the quadratures of motion.

\begin{figure}[b]
	\centering
	\includegraphics[width=0.4\columnwidth]{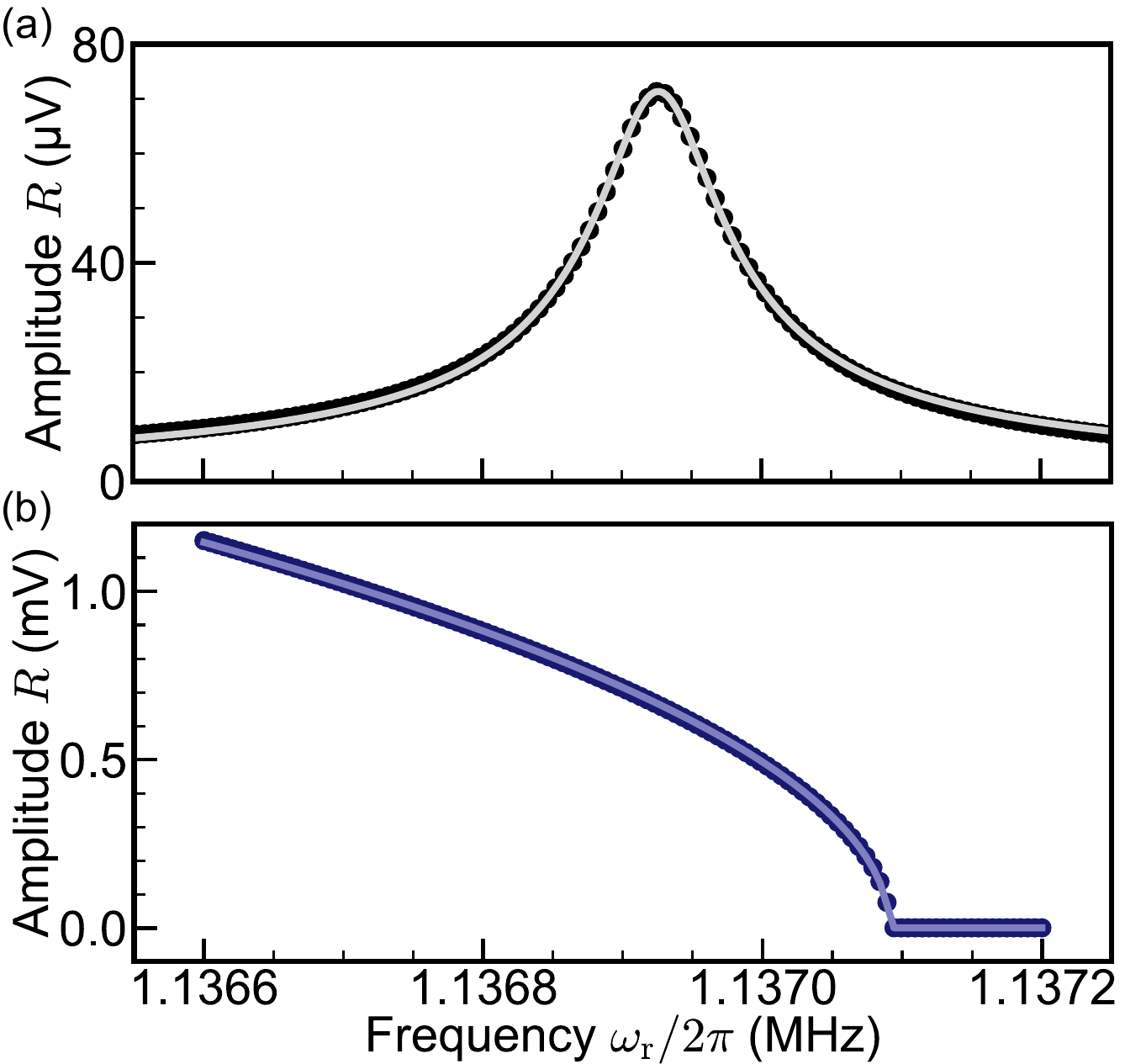}
	\caption{Device characterization. (a)~Linear displacement response at $\omega_\mathrm{r}$ of the device as a function of the frequency of the drive $\omega_\mathrm{r}$. By fitting Eq.~\eqref{App:eq-x-omega} (line) to our data (dots), we obtain the mechanical resonance frequency $\omega_0/2\pi = \SI{1.1369262(2)}{\mega\hertz}$ and decay rate $\Gamma/2\pi = \SI{84.4(5)}{\hertz}$. (b)~Parametric response at $\omega_\mathrm{r}$ as a function of the drive at  $2\omega_\mathrm{r}$. Fitting Eq.~\eqref{app:eq-ParamResp}  (line) to the data (dots), we obtain the Duffing nonlinearity $\beta =  \SI{-4.475(3)e16}{\volt^{-2}\second^{-2}}$. }
	\label{Fig:App1} 
\end{figure}

We now characterize the various parameters of our device and experiment. 

\textbf{Linear response to obtain $I$, $\Gamma$, and $\omega_0$.} We first obtain the energy decay rate and resonance frequency of our resonator by measuring its linear response to a drive. We obtain the resonator's linear response by applying a linear (weak) drive of amplitude $U= \SI{0.45}{\milli\volt}$. We then sweep the drive angular frequency $\omega_\mathrm{r}$ while measuring the device amplitude response $R$ at that same frequency, see Fig.~\ref{Fig:App1}(a). We fit the equation~\cite{Dumont_2024, Eichler_Zilberberg_book}
\begin{align}\label{App:eq-x-omega}
  R(\omega_\mathrm{r}) =  I U \left| \omega_0^2 -\omega_\mathrm{r}^2  - i\omega_\mathrm{r} \Gamma \right|^{-1} ,
\end{align}
to the measured linear response and obtain the resonance frequency $\omega_0/2\pi = \SI{1.1369262(2)}{\mega\hertz
}$, the energy decay rate
$\Gamma/2\pi = \SI{84.4(5)}{\hertz}$,
and the conversion factor from applied force to displacement $I = \SI{5.95(2)e8}{\second^{-2}}$, yielding a quality factor $Q \equiv \omega_0/\Gamma = \SI{13.47(7)e3}{}$.

\textbf{Parametric response to obtain $U_\mathrm{th}$, $C$, and $\beta$.} We now measure our device parametric response. We send a parametric drive tone at an angular frequency $2\omega_\mathrm{r}\approx 2\omega_0$, and measure the device response at $\omega_\mathrm{r}$, sweeping the drive from low to high frequencies.  By repeating such a parametric drive sweep for various voltages, we obtain  the Arnold tongue shown in Fig.~1(c) of the main text. We can fit the outline of this tongue using~\cite{Dumont_2024,Eichler_Zilberberg_book}
\begin{align}\label{app:eq-Arnold}
   U_0(\omega_\mathrm{r}) =    2C \sqrt{\frac{\Gamma^2\omega_\mathrm{r}^2}{\omega_0^4} + \left( 1 - \frac{\omega_\mathrm{r}^2}{\omega_0^2}\right)^2},
\end{align}
 to obtain the conversion factor $C=\SI{417(1)}{\volt}$, using the previously found $\Gamma$ as a fixed parameter and $\omega_0$ as a fit parameter to account for frequency drifts between the linear and parametric measurements. The  threshold voltage is found using $U_\mathrm{th}\equiv U_0(\omega_0)= 2C/Q = \SI{62.0(4)}{\milli\volt}$.

 We obtain the Duffing nonlinearity coefficient with a single parametric sweep,  with drive amplitude $U_0\approx\SI{270}{\milli\volt}$, but now using a sweep with decreasing frequencies, as shown in Fig.~\ref{Fig:App1}(b). We fit the parametric drive response~\cite{Dumont_2024, Eichler_Zilberberg_book}
\begin{align}\label{app:eq-ParamResp}
    R(\omega_\mathrm{r}) = \left( \frac{4 \omega_0^2}{3\beta}  \left[  \left( \frac{\omega_\mathrm{r}^2}{\omega_0^2}-1\right) \pm \left(\frac{\lambda^2}{4} - \frac{\Gamma^2 \omega_\mathrm{r}^2}{\omega_0^4}\right)^{1/2} \right]\right)^{1/2}\,,
\end{align}
 to our data, where $\lambda = U_0/C$ is the parametric drive. The conversion factor $C$ and the decay rate $\Gamma$ are fixed from the previous fits. The Duffing nonlinearity $\beta =  \SI{-4.475(3)e16}{\volt^{-2}\second^{-2}}$ and the natural angular frequency $\omega_0$ are left as fit parameters. The resonance frequency is left as a fit parameter to take into account drift in the resonance frequency between measurements.

\begin{figure*}[t]
	\centering
	\includegraphics[width=1
    \textwidth]{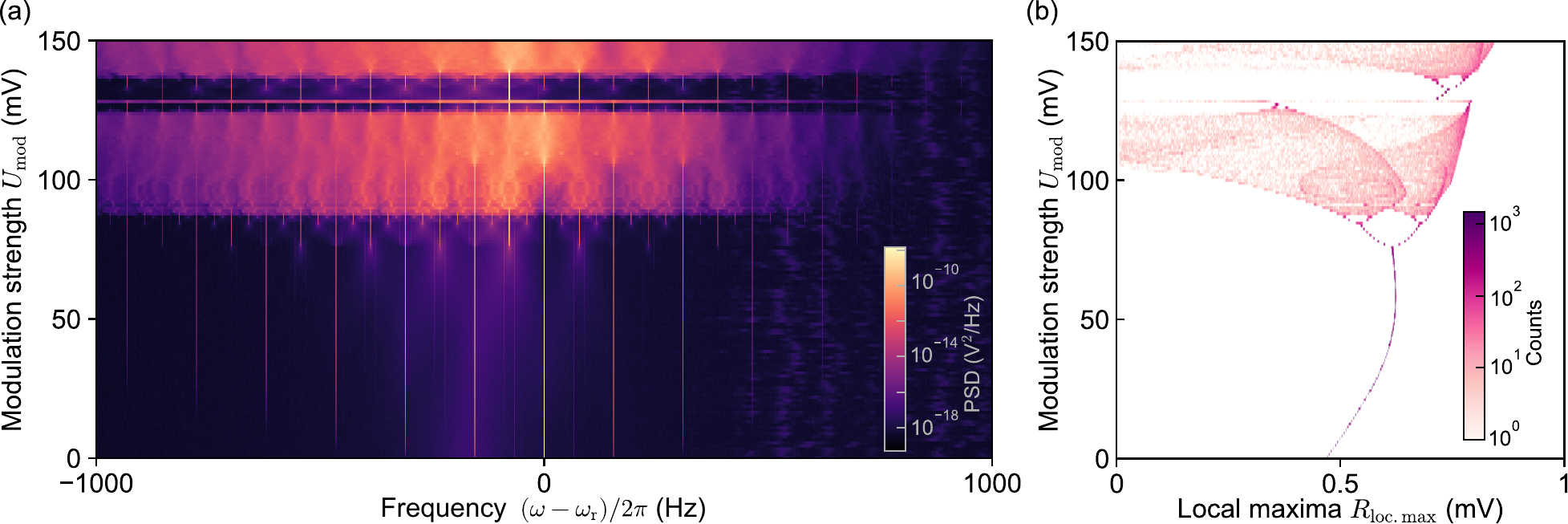}
	\caption{Period-doubling route to chaos. (a)~Displacement PSD of the amplitude-modulated KPO as a function of the modulation strength $U_\mathrm{mod}$. (b)~Bifurcation diagram obtained by finding the local maxima in amplitude $R_\mathrm{loc. max}$ of each time trace $R(t)$  and plotting their occurrence as a function of $U_\mathrm{mod}$. The period doubling, chaotic regions, and periodic windows of both the PSD and the bifurcation diagram line up with each other, as expected.}
	\label{sFigPSDplusBif} 
\end{figure*}

\textbf{Fit to period doubling to obtain $\chi$.}  To obtain the nonlinear damping, we fit the period-doubling thresholds of our numerical simulations (see Sec.~\ref{sssec:spectral}) to the measured thresholds. We keep all measured parameters in our model and use the detuning $(\omega_\mathrm{r}-\omega_0)/2\pi$, to account for frequency drift, and the nonlinear damping $\nu$ as fit parameters. Doing so, we obtain $\nu=0.0338$ and $(\omega_\mathrm{r}-\omega_0)/2\pi\approx\SI{-2.31}{\hertz}$. This translates to nonlinear damping $\chi\approx\SI{4.2e8}{\volt^{-2}\second^{-1}}$. The detuning is within $\SI{1.1}{\hertz}$ of the value set by the measured $\omega_0$ and $\omega_\mathrm{r}$. The fitted model predicts period doublings at $\SI{75.42}{\milli\volt}$ and $\SI{84.18}{\milli\volt}$ and accumulation at $\SI{87.45}{\milli\volt}$, within $\SI{1}{\milli\volt}$ of the measured $\SI{76}{\milli\volt}$, $\SI{84}{\milli\volt}$, and $\SI{87}{\milli\volt}$.

\textbf{Obtaining $B$.} The conversion between the diffusion constant $D$ and the applied voltage noise $\sigma_V$ follows $D=B\sigma_V^2$. The value is $B\approx I^2/(4\mathrm{BW}) = \SI{3.0e9}{\second^{-3}}$, with $I$ the conversion factor from applied force to displacement and $\mathrm{BW}=\SI{30}{\mega\hertz}$ the bandwidth of the noise.

\textbf{Link between PSD and bifurcation map.} In addition to the bifurcation map, we measure the power spectral density (PSD) of the motion of our oscillator for various modulation strengths $U_\mathrm{mod}$, see Fig.~\ref{sFigPSDplusBif}. We observe period doubling in the PSD as additional peaks at half the interval of the other peaks. Then, the chaotic regions appear as broad spectra, and the periodic windows as a few narrow peaks. As expected, the various transitions in the PSD of Fig.~\ref{sFigPSDplusBif}(a) agree well with the ones in the bifurcation diagram of Fig.~\ref{sFigPSDplusBif}(b).


\section{Theory of the amplitude-modulated Kerr parametric oscillator}
\label{sec:theory}

In this section we derive the slow flow of the amplitude-modulated Kerr parametric oscillator and use it to map out the sideband sweep of the experiment. We first obtain the phase states of the unmodulated oscillator and their stability (Secs.~\ref{sssec:eom} and \ref{sssec:phasestate}). Their linear response sets the frequency $\Omega_*$ that the sideband drives resonantly (Sec.~\ref{sssec:Omegastar}). We then introduce the stroboscopic map and the largest Lyapunov exponent, and use them together with the PSD to identify the landmarks of the sweep (Sec.~\ref{sssec:spectral}). Sections~\ref{sec:flip} and \ref{sec:chaos} explain these landmarks one by one.

\subsection{From the equation of motion to the slow amplitude}
\label{sssec:eom}

We now derive the slow-flow equations of our system. We start from the equation of motion of the main text,
\begin{equation}
x''+\omega_0^{2}\bigl[1-\tilde\lambda(t)\cos(2\omega_\mathrm{r} t)\bigr]x+\Gamma x'+\beta x^{3}+\chi x^{2}x'=\xi(t),
\qquad
\tilde\lambda(t)=\lambda+\lambda_{\mathrm{mod}}\cos(\omega_{\mathrm{mod}} t),
\label{eq:eom}
\end{equation}
with primes denoting derivatives with respect to time $t$, i.e., $\mathrm{d}/\mathrm{d}t$, $\omega_0$ the natural frequency, $2\omega_\mathrm{r}\approx2\omega_0$ the parametric drive rate, $\omega_{\mathrm{mod}}\ll\omega_0$ the sideband rate, $\Gamma$ the linewidth (quality factor $Q=\omega_0/\Gamma$), $\beta$ the Duffing coefficient, $\chi$ the nonlinear damping, and $\xi(t)$ a Gaussian white force noise. The drive strength $\tilde\lambda(t)$ consists of a static component $\lambda$ and a slow sideband of amplitude $\lambda_{\mathrm{mod}}\ll 1$. Throughout this section we set $\xi=0$ and reinstate noise only for the switching statistics of the main text and of Sec.~\ref{sec:switching}. 

It is convenient to rescale time and coordinate through $\tau=\omega_0 t$ and $X(\tau)=x(t)/x_0$ with $x_0=\omega_0/\sqrt{|\beta|}$; writing dots for $\mathrm{d}/\mathrm{d}\tau$, Eq.~\eqref{eq:eom} becomes
\begin{equation}
\ddot X+\bigl[1-\tilde\lambda(\tau)\cos(2\Omega_p\tau)\bigr]X+\gamma\dot X+\alpha X^{3}+2\nu X^{2}\dot X=0,
\qquad
\tilde\lambda(\tau)=\lambda+\lambda_{\mathrm{mod}}\cos(\delta\tau),
\label{eq:dimensionless}
\end{equation}
with the dimensionless parameters $\Omega_p\equiv\omega_\mathrm{r}/\omega_0$, $\Delta\equiv(\Omega_p^{2}-1)/2\Omega_p=(\omega_\mathrm{r}^{2}-\omega_0^{2})/2\omega_\mathrm{r}\omega_0$, $\gamma\equiv\Gamma/\omega_0$, $\delta\equiv\omega_{\mathrm{mod}}/\omega_0$, $\alpha\equiv\mathrm{sign}(\beta)$, and $\nu\equiv\chi\omega_0/(2|\beta|)$.

Assuming we are near the $2\!:\!1$ parametric resonance, $\Omega_p\approx1$, we introduce the slow complex amplitude~\cite{Eichler_Zilberberg_book,Lifshitz_Cross,DykmanBook}
\begin{equation}
X(\tau)=A(\tau)\,e^{i\Omega_p\tau}+A^{*}(\tau)\,e^{-i\Omega_p\tau}.
\end{equation}
Substituting this into the dimensionless equation~\eqref{eq:dimensionless} and averaging over the fast oscillations in $\Omega_p$, we obtain the averaged equations of motion for the complex amplitude $A$:
\begin{equation}
\dot A=-\!\left(\frac{\gamma}{2}+i\Delta\right)\!A-i\,\frac{\tilde\lambda(\tau)}{4}\,A^{*}-(i\kappa+\nu)|A|^{2}A,
\qquad
\kappa:=-\tfrac{3}{2}\,\mathrm{sign}(\beta).
\label{eq:slowA}
\end{equation}
All numerical simulations below use $U_{\mathrm{th}}=\SI{62}{\milli\volt}$, $\Gamma/2\pi=\SI{84.4}{\hertz}$, and the fitted parameters from Sec.~\ref{sec:exp_setup}, $(\omega_\mathrm{r}-\omega_0)/2\pi=\SI{-2.3125}{\hertz}$ and $\nu/\kappa=0.02252$ ($\nu\approx 0.0338$). Note that the nonlinear damping vanishes at the origin and leaves the parametric threshold~\eqref{eq:threshold} unchanged. For the analytic derivations below, we set $\nu=0$ for simplicity.

In the laboratory frame the modulated pump consists of a central tone and two sidebands,
\begin{equation}
\tilde\lambda(t)\cos(2\omega_\mathrm{r} t)
= \lambda\cos(2\omega_\mathrm{r} t)
+ \tfrac{\lambda_{\mathrm{mod}}}{2}\bigl[\cos\bigl((2\omega_\mathrm{r}{+}\omega_{\mathrm{mod}})t\bigr)
+ \cos\bigl((2\omega_\mathrm{r}{-}\omega_{\mathrm{mod}})t\bigr)\bigr],
\label{eq:sidebands}
\end{equation}
and averaging maps the central tone to the constant gain $\lambda/4$ and the sidebands to $(\lambda_{\mathrm{mod}}/4)\cos(\delta\tau)$ in Eq.~\eqref{eq:slowA}. Unlike a secular or high-frequency expansion, which yields an autonomous slow flow~\cite{Alvarez_2024,seibold2024}, Eq.~\eqref{eq:slowA} retains the sideband explicitly, since the modulation frequency
$\omega_{\mathrm{mod}}$ is comparable to the linewidth $\Gamma$ (equivalently $\delta
\sim \gamma$) rather than much larger than the slow-flow rates. We average only over the carrier, treating $\tilde\lambda(\tau)$ as a slowly varying parameter~\cite{Kevorkian1987,SandersVerhulst2007}, which requires
\begin{equation}
\max\Bigl\{|\Delta|,\ \tfrac{\tilde\lambda}{4},\ \tfrac{\gamma}{2},\ \kappa|A|^2,\ \delta\Bigr\}\ll1 .
\end{equation}
In dimensionless form, the quadratures satisfy $A=(u+iv)/2$, giving $X=u\cos(\Omega_p\tau)-v\sin(\Omega_p\tau)$ (related to the dimensional main-text quadratures by the scale $x_0$), with the origin of the demodulation phase being a reference choice.

\subsection{Phase states and the $\mathbb{Z}_{2}$ symmetry}
\label{sssec:phasestate}
In this section, we derive the phase states of our system when there is no modulation of the parametric drive strength. When the sideband is absent ($\lambda_{\mathrm{mod}}=0$), the drive is constant, $\tilde\lambda\equiv\lambda$, and Eq.~\eqref{eq:slowA} is autonomous. The stability of a stationary state $A$ then follows from the linearization of Eq.~\eqref{eq:slowA} in $(\delta A,\delta A^{*})$, with Jacobian
\begin{equation}
J(A)=\begin{pmatrix}
-\tfrac{\gamma}{2}-i\bigl(\Delta+2\kappa|A|^{2}\bigr) & -i\bigl(\tfrac{\lambda}{4}+\kappa A^{2}\bigr)\\[2pt]
i\bigl(\tfrac{\lambda}{4}+\kappa A^{*2}\bigr) & -\tfrac{\gamma}{2}+i\bigl(\Delta+2\kappa|A|^{2}\bigr)
\end{pmatrix},
\label{eq:jacobian}
\end{equation}
following
\begin{equation}
   \frac{d}{d\tau} \begin{pmatrix}
        \delta A\\
        \delta A^*
    \end{pmatrix}= J(A) \begin{pmatrix}
        \delta A\\
        \delta A^*
    \end{pmatrix} ,
\end{equation}
so that $\operatorname{tr}J=-\gamma$ and $\det J=\gamma^{2}/4+(\Delta+2\kappa|A|^{2})^{2}-|\lambda/4+\kappa A^{2}|^{2}$. The trace is always negative, implying that a stationary state is stable for $\det J>0$ and a saddle for $\det J<0$, and its bifurcations happen at $\det J=0$. At the origin, $\det J(0)=\gamma^{2}/4+\Delta^{2}-\lambda^{2}/16$ vanishes at the parametric threshold shown in Fig.~1 of the main text,
\begin{equation}
\lambda_{\mathrm{th}}(\Delta)=2\sqrt{\gamma^{2}+4\Delta^{2}},
\qquad
\lambda_{\mathrm{th}}(0)=2\gamma,
\label{eq:threshold}
\end{equation}
above which the trivial state loses stability~\cite{Eichler_Zilberberg_book,ameye2025}.

\begin{figure}[t]
\centering
\includegraphics[width=\columnwidth]{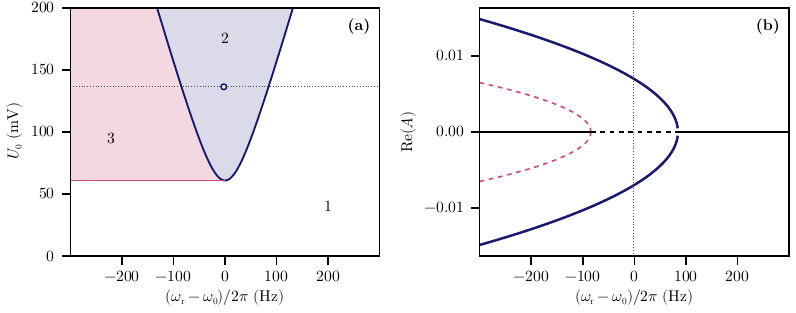}
\caption{Stationary states of the unmodulated slow flow, Eq.~\eqref{eq:slowA} with $\lambda_{\mathrm{mod}}=0$. (a) Number of stable states versus the detuning $(\omega_\mathrm{r}-\omega_0)/2\pi$ and the pump amplitude $U_0$, bounded by the lines $\det J=0$ of Eq.~\eqref{eq:jacobian} at the origin, $\lambda=\lambda_{\mathrm{th}}(\Delta)$ (blue), and at the phase states, $\lambda=2\gamma$ (pink). Circle: measured operating point. (b) Real part $\mathrm{Re}(A)$ of the stationary states along the dotted cut in (a), at $U_0=\SI{136.4}{\milli\volt}$: origin (black), phase states (blue), and unstable phase states (pink), with stable states solid and unstable states dashed.}
\label{fig:phase_diagram}
\end{figure}

Above threshold, set by Eq.~\eqref{eq:threshold}, the slow flow~\eqref{eq:slowA} acquires two stable equilibria $\pm A_*$, the parametric \emph{phase states}~\cite{Eichler_Zilberberg_book,Alvarez_2024,ameye2025}. They follow a $\mathbb{Z}_{2}$ symmetry $A\mapsto -A$ inherited from the $2\!:\!1$ parametric drive: they have equal amplitudes and opposite phases. In polar form, $A=Re^{i\phi}$ with $R\ge 0$, the slow-flow equations become
\begin{equation}
\dot R=\Bigl[-\tfrac{\gamma}{2}-\tfrac{\tilde\lambda(\tau)}{4}\sin 2\phi\Bigr]R,
\qquad
\dot\phi=-\Delta-\kappa R^{2}-\tfrac{\tilde\lambda(\tau)}{4}\cos 2\phi,
\label{eq:polar}
\end{equation}
derived using Eq.~\eqref{eq:slowA} and its complex conjugate. At $\lambda_{\mathrm{mod}}=0$ the stationary ($\dot{R}=\dot{\phi}=0$) phase state $(R_*,\phi_*)$ obeys
\begin{equation}
\sin 2\phi_*=-\frac{2\gamma}{\lambda},
\qquad
\kappa R_*^{\,2}=-\Delta-\tfrac{\lambda}{4}\cos 2\phi_*.
\label{eq:phasestate}
\end{equation}
Evaluating Eq.~\eqref{eq:jacobian} on Eq.~\eqref{eq:phasestate} gives
\begin{equation}
\det J(A_*)=4\kappa R_*^{\,2}\bigl(\kappa R_*^{\,2}+\Delta\bigr)=-\lambda\,\kappa R_*^{\,2}\cos 2\phi_* .
\label{eq:detJstar}
\end{equation}
The root with $\cos 2\phi_*=-\sqrt{1-4\gamma^{2}/\lambda^{2}}$ is therefore stable, with
\begin{equation}
\kappa R_*^{\,2}=\tfrac{1}{4}\sqrt{\lambda^{2}-4\gamma^{2}}-\Delta,
\label{eq:Rstar}
\end{equation}
while the root with $\cos 2\phi_*>0$ is a saddle. The two roots merge when $\det J(A_*)=0$, i.e., at $\lambda=2\gamma$. Requiring $\kappa R_*^{\,2}>0$ yields the phase diagram of Fig.~\ref{fig:phase_diagram}(a), with regions labeled by their number of stable states. Inside the tongue (blue) only two phase states appear. The device operates near the center of the tongue (circle), where the two phase states are the only attractors. The modulated dynamics below therefore starts from one phase state, and its response is set by how that state relaxes after a small perturbation.

\subsection{The phase-state resonance}
\label{sssec:Omegastar}

We now show that small fluctuations about a phase state behave as a damped harmonic oscillator, which the sideband modulation drives~\cite{Belardinelli2026quasiperiodicity}. Since $\operatorname{tr}J=-\gamma$, the eigenvalues $s$ of $J(A_*)$, i.e., the complex rates in $\delta A\propto e^{s\tau}$, solve $s^{2}+\gamma s+\det J(A_*)=0$. A phase state therefore relaxes like a damped oscillator with squared natural frequency $\det J(A_*)$. To identify the oscillating variable, we linearize Eq.~\eqref{eq:polar} about $(R_*,\phi_*)$ via $R=R_*+\rho$, $\phi=\phi_*+\varphi$ at $\lambda_{\mathrm{mod}}=0$:
\begin{equation}
\dot\rho=\tfrac{1}{2}\sqrt{\lambda^{2}-4\gamma^{2}}\,R_*\,\varphi,
\qquad
\dot\varphi=-2\kappa R_*\,\rho-\gamma\,\varphi.
\end{equation}
Combining both equations produces a single closed equation for the phase fluctuation,
\begin{equation}
\ddot\varphi+\gamma\,\dot\varphi+\Omega_*^{2}\,\varphi=0,
\qquad
\Omega_*^{2}=\det J(A_*)=\sqrt{\lambda^{2}-4\gamma^{2}}\,\kappa R_*^{\,2}=\frac{\lambda^{2}}{4}-\gamma^{2}-\Delta\sqrt{\lambda^{2}-4\gamma^{2}}.
\label{eq:Omegastar}
\end{equation}
Equation~\eqref{eq:Omegastar} predicts damped phase oscillations at \SI{165.8}{\hertz}. Including the fitted nonlinear damping shifts this frequency to \SI{163.8}{\hertz}.

Switching on the sideband modulation turns this oscillation into a driven oscillator. To linear order, Eq.~\eqref{eq:Omegastar} acquires a force at the modulation frequency $\delta$ (derived in Sec.~\ref{ssec:forced}), and the response of the phase state is set by the ratio $\delta/\Omega_*$. For $\delta\ll\Omega_*$ the modulation is slow, and the phase state adiabatically tracks the equilibrium~\eqref{eq:phasestate} of the instantaneous drive $\tilde\lambda(\tau)$. For $\delta\gg\Omega_*$ the modulation is too fast for the phase to follow. The driven phase oscillation then falls off as $(\Omega_*/\delta)^2$, and the phase state feels only the mean drive $\lambda$. For $\delta\approx\Omega_*$ the sideband drives the phase-state resonance, and the response exceeds the adiabatic one by its quality factor $\Omega_*/\gamma$. The experiment operates in this near-resonant regime, with $\omega_{\mathrm{mod}}/2\pi=\SI{155}{\hertz}$ close to the damped frequency of $\SI{163.8}{\hertz}$. The phase oscillation is then large enough for the nonlinear terms to matter. Before analyzing this regime in Sec.~\ref{sec:flip}, we map out the full response of Eq.~\eqref{eq:slowA} to the sideband sweep.

\subsection{Stroboscopic map and the sideband sweep}
\label{sssec:spectral}

\begin{figure}[t]
\centering
\includegraphics[width=\columnwidth]{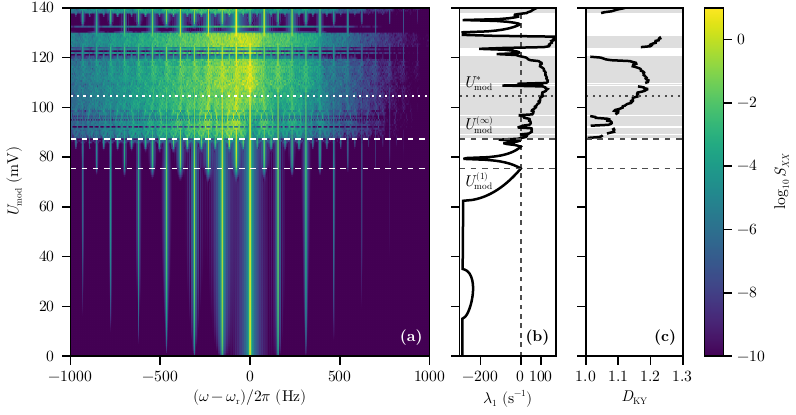}
\caption{Spectral and Lyapunov signatures of the driven slow flow on an upward $U_{\mathrm{mod}}$ sweep. (a) Displacement PSD $S_{XX}$ versus detuning $(\omega-\omega_\mathrm{r})/2\pi$ from the carrier $\omega_\mathrm{r}$. Lines spaced by $f_{\mathrm{mod}}=\SI{155}{\hertz}$ acquire subharmonics after the first period doubling at $\SI{75.42}{\milli\volt}$ and become broadband near accumulation at $\SI{87.45}{\milli\volt}$ (dashed). (b) Largest Lyapunov exponent, negative on stable periodic orbits and positive in chaotic regions (shaded), with periodic windows. (c) Kaplan--Yorke dimension $D_{\mathrm{KY}}=1+\lambda_1/|\lambda_2|$ in chaotic regions. The dotted line marks the model's merging crisis near $\SI{104.63}{\milli\volt}$.}
\label{fig:PSD_lyapunov}
\end{figure}

With modulation, Eq.~\eqref{eq:slowA} is periodic in $\tau$ with the modulation period $T_{\mathrm{mod}}=2\pi/\delta$. We therefore sample the continuous-time solution $\mathbf x=(u,v)$ once per period, which defines the stroboscopic map
\begin{equation}
S:\;\mathbf{x}_n=\bigl(u(nT_{\mathrm{mod}}),\,v(nT_{\mathrm{mod}})\bigr)
\;\mapsto\;\mathbf{x}_{n+1}.
\label{eq:strobo}
\end{equation}
A periodic orbit of period $pT_{\mathrm{mod}}$ is a fixed point of $S^{p}$ and visits $p$ distinct points of the map. 

We characterize the motion using the displacement power spectral density (PSD) $S_{XX}(\omega)$ and the Lyapunov exponents. We reconstruct $X(\tau)$ from the numerical solution of Eq.~\eqref{eq:slowA} and compute $S_{XX}(\omega)$ with a Hann-windowed periodogram. Frequencies are in units of $\omega_0/2\pi$; multiplying the PSD by $x_0^2\,2\pi/\omega_0\approx10^{-9}\,\mathrm{V^2/Hz}$ gives laboratory units. The resulting PSD is shown in Fig.~\ref{fig:PSD_lyapunov}(a) for an upward sweep of $U_{\mathrm{mod}}$.

The largest Lyapunov exponent $\lambda_1$ is the mean exponential rate at which nearby trajectories separate~\cite{DatserisParlitz2022}. We write Eq.~\eqref{eq:slowA} in the quadratures as $\dot{\mathbf x}=\mathbf f(\mathbf x,\tau)$. A small perturbation $\delta\mathbf x$ of a trajectory $\mathbf x(\tau)$ obeys the linearized equation $\delta\dot{\mathbf x}=J(\tau)\,\delta\mathbf x$, where $J(\tau)$ is the Jacobian of $\mathbf f$ evaluated along $\mathbf x(\tau)$. Its solution, $\delta\mathbf x(\tau)=\Phi(\tau)\,\delta\mathbf x(0)$, defines the fundamental matrix $\Phi$, with $\dot\Phi=J\Phi$ and $\Phi(0)=I$. The largest Lyapunov exponent is the asymptotic growth rate of a generic perturbation,
\begin{equation}
\lambda_1=\lim_{\tau\to\infty}\frac{1}{\tau}\ln\bigl\|\Phi(\tau)\,\mathbf e\bigr\|
\label{eq:lyapunov}
\end{equation}
with $\mathbf e$ a unit vector. We compute $\lambda_1$ numerically with ChaosTools.jl~\cite{Datseris2018}.  A positive $\lambda_1$  proves exponential sensitivity to initial conditions, i.e., deterministic chaos. On a periodic orbit $\mathbf x_p(\tau)$ of period $T$, the fundamental matrix after one period,
\begin{equation}
M\;\equiv\;\Phi(T),
\label{eq:monodromy}
\end{equation}
is the monodromy matrix, i.e., the linearization of $S^{p}$ at the fixed point. Its eigenvalues $\mu_i$ are the Floquet multipliers. The orbit is stable for $|\mu_i|<1$ and period-doubles when a multiplier crosses $-1$, i.e., when
\begin{equation}
1 + \operatorname{tr}(M) + \det(M) = 0.
\label{eq:flipcondition}
\end{equation}
On such an orbit $\lambda_1=\ln|\mu_1|/T$, with $\mu_1$ the largest multiplier. Hence $\lambda_1<0$ on a stable orbit and $\lambda_1=0$ at each period doubling, which is how the cascade shows up in Fig.~\ref{fig:PSD_lyapunov}. With nonlinear damping, $\operatorname{tr}J=-\gamma-4\nu|A|^2$, so the two Lyapunov exponents $\lambda_1\ge\lambda_2$ sum to $-\gamma-4\nu\langle|A|^2\rangle$ along an attractor. Phase-space areas therefore contract and every attractor has zero area. On a chaotic attractor the flow stretches along one direction while contracting along the other, and its Kaplan--Yorke dimension $D_{\mathrm{KY}}=1+\lambda_1/|\lambda_2|$ lies between 1 and 2~\cite{Kaplan1979,Frederickson1983,Ott2002}. For a two-dimensional map such as $S$, $D_{\mathrm{KY}}$ equals the information dimension of the attractor~\cite{Young1982}, i.e., the dimension of the set weighted by how often the trajectory visits each part of it.

Figure~\ref{fig:PSD_lyapunov} shows the spectrum, $\lambda_1$, and $D_{\mathrm{KY}}$ as $U_{\mathrm{mod}}$ is swept upward from zero, starting in one of the two phase states. At $U_{\mathrm{mod}}=0$ the phase state is a fixed point of Eq.~\eqref{eq:slowA}, and the spectrum is a single line at $\omega_\mathrm{r}$. A finite $U_{\mathrm{mod}}$ modulates the gain at $\omega_{\mathrm{mod}}$, making the fixed point a periodic orbit with the modulation period $T_{\mathrm{mod}}$, whose spectrum consists of lines at $\omega_\mathrm{r}+k\omega_{\mathrm{mod}}$, $k\in\mathbb Z$. This orbit still attracts nearby trajectories in all directions, hence $\lambda_1<0$.

At $U_{\mathrm{mod}}^{(1)}=\SI{75.42}{\milli\volt}$, the number of sidebands doubles: new lines appear halfway between the existing ones, at $\omega_\mathrm{r}+(k+1/2)\omega_{\mathrm{mod}}$. The motion now repeats only every $2T_{\mathrm{mod}}$, showing that the system underwent a period-doubling bifurcation. At this point $\lambda_1$ rises to zero, as the orbit becomes marginally stable. Increasing $U_{\mathrm{mod}}$ further, the orbit doubles again and again at ever shorter intervals, and $\lambda_1$ touches zero at each doubling. These doublings accumulate at $U_{\mathrm{mod}}^{(\infty)}=\SI{87.45}{\milli\volt}$. Beyond this point $\lambda_1>0$ and the lines broaden into a continuum: each phase state now carries its own chaotic attractor. At $U_{\mathrm{mod}}^{*}=\SI{104.63}{\milli\volt}$ the two attractors merge into one, in a merging crisis. At larger $U_{\mathrm{mod}}$, periodic windows interrupt the chaos, where discrete lines return and $\lambda_1<0$. For the rest of the supplement, we focus on these transition points. In Sec.~\ref{sec:flip}, we explain the first period doubling at $U_{\mathrm{mod}}^{(1)}$ and the cascade up to $U_{\mathrm{mod}}^{(\infty)}$. In Sec.~\ref{sec:chaos}, we show how this leads to chaos and a merging crisis at $U_{\mathrm{mod}}^{*}$.

\section{Period-doubling route to twin chaotic attractors}
\label{sec:flip}
In this section, we explain how the modulation leads to a period-doubling route to chaos, building on the phase-state resonance of Sec.~\ref{sssec:Omegastar}. The modulation of the parametric drive excites the phase oscillation at $\delta$, which produces the periodic orbit behind the comb below $U_{\mathrm{mod}}^{(1)}$, the locked orbit (Sec.~\ref{ssec:forced}). Then, the Kerr softening lowers the frequency of perturbations about this orbit as it grows, until the frequency is roughly half the modulation frequency and the motion is parametrically amplified, which doubles the period (Sec.~\ref{ssec:onset}). Finally, the doubled orbit loses stability in the same way, and the repeated doublings accumulate at $U_{\mathrm{mod}}^{(\infty)}$ (Sec.~\ref{ssec:feigenbaum}).

\subsection{Forced equation and locked orbit}
\label{ssec:forced}

With modulation, the phase state becomes a periodic orbit. Our goal in this and the next subsection is to show that perturbations of this orbit obey a Hill equation, i.e., a damped oscillator with a periodic stiffness, whose principal parametric resonance is the classic mechanism of period doubling~\cite{mclachlan1951theory}. As in Sec.~\ref{sssec:Omegastar}, we write $\varphi=\phi-\phi_*$ for the phase deviation from the unmodulated phase state $(R_*,\phi_*)$. Unlike there, we eliminate the amplitude from the full Eq.~\eqref{eq:polar} before any expansion. Solving the phase equation of Eq.~\eqref{eq:polar} for $\kappa R^{2}$, differentiating it with respect to $\tau$, and inserting the amplitude equation, the terms proportional to $\dot\phi\sin2\phi$ cancel, and we obtain the closed equation
\begin{equation}
\ddot\phi+\gamma\dot\phi+V(\phi,\tau)=0,
\qquad
V=2\Bigl(\Delta+\tfrac{\tilde\lambda}{4}\cos2\phi\Bigr)\Bigl(\tfrac{\gamma}{2}+\tfrac{\tilde\lambda}{4}\sin2\phi\Bigr)
+\tfrac{1}{4}\dot{\tilde\lambda}\cos2\phi .
\label{eq:exactphi}
\end{equation}
Equation~\eqref{eq:exactphi} is exact under the slow-flow approximation derived in Sec.~\ref{sssec:eom}. We substitute $\phi=\phi_*+\varphi$ and expand $V$ to cubic order in $\varphi$, keeping $\tilde\lambda(\tau)$ exact. Cubic order is the lowest that gives the stiffness felt by a perturbation consistently to second order in the orbit amplitude, which is the order at which the Kerr softening enters. This suffices for our purpose of demonstrating the mechanism, at the price of a shifted threshold (Sec.~\ref{ssec:onset}). The expansion gives
\begin{equation}
\ddot\varphi+\gamma\dot\varphi+k_1(\tau)\varphi+k_2(\tau)\varphi^{2}+k_3(\tau)\varphi^{3}=-k_0(\tau),
\qquad
k_n=\frac{1}{n!}\,\partial_\phi^{\,n}V\big|_{\phi_*}.
\label{eq:forced}
\end{equation}
Since $V$ is quadratic in $\tilde\lambda$, each $k_n$ contains only the harmonics $0$, $\delta$ and $2\delta$. Without modulation, $k_0=0$ by Eq.~\eqref{eq:phasestate} and $k_1=\Omega_*^{2}$, so Eq.~\eqref{eq:forced} reduces to the phase-state resonance~\eqref{eq:Omegastar}. 
The modulation adds two ingredients. The term $-k_0$ is a force at $\delta$ that drives the resonance, while the oscillating parts of $k_{1,2,3}$ make its restoring force periodic in time. The first ingredient creates the locked orbit, and the second destabilizes it.

The locked orbit is the periodic solution of Eq.~\eqref{eq:forced} with the modulation period $2\pi/\delta$. We approximate it by
\begin{equation}
\varphi_p(\tau)=\varphi_0+\bigl(Z_1e^{i\delta\tau}+Z_2e^{2i\delta\tau}+\text{c.c.}\bigr),
\label{eq:lockedorbit}
\end{equation}
and obtain $\varphi_0$, $Z_1$ and $Z_2$ by harmonic balance~\cite{kovsata2022harmonicbalance}, i.e., by projecting Eq.~\eqref{eq:forced} onto $1$, $e^{i\delta\tau}$ and $e^{2i\delta\tau}$. To this end we write $k_n(\tau)=k_{n,0}+\bigl(k_{n,1}e^{i\delta\tau}+k_{n,2}e^{2i\delta\tau}+\text{c.c.}\bigr)$. With $\tilde\lambda=\lambda+\lambda_{\mathrm{mod}}\cos\delta\tau$, Eq.~\eqref{eq:exactphi} gives
\begin{equation}
\begin{aligned}
k_{n,0}&=\frac{1}{n!}\,\partial_\phi^{\,n}\Bigl[\frac{\lambda}{2}\Bigl(\Delta\sin2\phi+\frac{\gamma}{2}\cos2\phi\Bigr)+\frac{\lambda^{2}+\lambda_{\mathrm{mod}}^{2}/2}{16}\sin4\phi\Bigr]_{\phi_*}+\Delta\gamma\,\delta_{n0},\\
k_{n,1}&=\frac{\lambda_{\mathrm{mod}}}{n!}\,\partial_\phi^{\,n}\Bigl[\frac{1}{4}\Bigl(\Delta\sin2\phi+\frac{\gamma}{2}\cos2\phi\Bigr)+\frac{\lambda}{16}\sin4\phi+\frac{i\delta}{8}\cos2\phi\Bigr]_{\phi_*},\\
k_{n,2}&=\frac{\lambda_{\mathrm{mod}}^{2}}{64\,n!}\,\partial_\phi^{\,n}\sin4\phi\,\big|_{\phi_*}.
\end{aligned}
\label{eq:kfourier}
\end{equation}
The balance of the harmonics $0$, $\delta$ and $2\delta$ then reads
\begin{subequations}
\label{eq:hb}
\begin{align}
0={}&k_{0,0}+k_{1,0}\varphi_0+k_{2,0}\bigl(\varphi_0^{2}+2|Z_1|^{2}+2|Z_2|^{2}\bigr)+k_{3,0}\bigl[\varphi_0^{3}+6\varphi_0\bigl(|Z_1|^{2}+|Z_2|^{2}\bigr)+6\,\mathrm{Re}\bigl(Z_1^{2}\bar Z_2\bigr)\bigr]
\nonumber\\
&+2\,\mathrm{Re}\Bigl\{\bar k_{1,1}Z_1+\bar k_{1,2}Z_2+2\bar k_{2,1}\bigl(\varphi_0Z_1+\bar Z_1Z_2\bigr)+\bar k_{2,2}\bigl(Z_1^{2}+2\varphi_0Z_2\bigr)
\nonumber\\
&\quad+3\bar k_{3,1}\bigl(\varphi_0^{2}Z_1+|Z_1|^{2}Z_1+2|Z_2|^{2}Z_1+2\varphi_0\bar Z_1Z_2\bigr)+3\bar k_{3,2}\bigl(\varphi_0Z_1^{2}+\varphi_0^{2}Z_2+2|Z_1|^{2}Z_2+|Z_2|^{2}Z_2\bigr)\Bigr\},
\label{eq:hb0}\\[4pt]
0={}&\bigl(i\gamma\delta-\delta^{2}+k_{1,0}\bigr)Z_1+k_{0,1}+k_{1,1}\varphi_0+\bar k_{1,1}Z_2+k_{1,2}\bar Z_1
\nonumber\\
&+2k_{2,0}\bigl(\varphi_0Z_1+\bar Z_1Z_2\bigr)+k_{2,1}\bigl(\varphi_0^{2}+2|Z_1|^{2}+2|Z_2|^{2}\bigr)+\bar k_{2,1}\bigl(Z_1^{2}+2\varphi_0Z_2\bigr)+2k_{2,2}\bigl(\varphi_0\bar Z_1+Z_1\bar Z_2\bigr)+2\bar k_{2,2}Z_1Z_2
\nonumber\\
&+3k_{3,0}\bigl(\varphi_0^{2}Z_1+|Z_1|^{2}Z_1+2|Z_2|^{2}Z_1+2\varphi_0\bar Z_1Z_2\bigr)+k_{3,1}\bigl[\varphi_0^{3}+6\varphi_0\bigl(|Z_1|^{2}+|Z_2|^{2}\bigr)+6\,\mathrm{Re}\bigl(Z_1^{2}\bar Z_2\bigr)\bigr]
\nonumber\\
&+3\bar k_{3,1}\bigl(\varphi_0Z_1^{2}+\varphi_0^{2}Z_2+2|Z_1|^{2}Z_2+|Z_2|^{2}Z_2\bigr)+3k_{3,2}\bigl(\varphi_0^{2}\bar Z_1+|Z_1|^{2}\bar Z_1+2|Z_2|^{2}\bar Z_1+2\varphi_0Z_1\bar Z_2\bigr)
\nonumber\\
&+\bar k_{3,2}\bigl(Z_1^{3}+6\varphi_0Z_1Z_2+3\bar Z_1Z_2^{2}\bigr),
\label{eq:hb1}\\[4pt]
0={}&\bigl(2i\gamma\delta-4\delta^{2}+k_{1,0}\bigr)Z_2+k_{0,2}+k_{1,1}Z_1+k_{1,2}\varphi_0
\nonumber\\
&+k_{2,0}\bigl(Z_1^{2}+2\varphi_0Z_2\bigr)+2k_{2,1}\bigl(\varphi_0Z_1+\bar Z_1Z_2\bigr)+2\bar k_{2,1}Z_1Z_2+k_{2,2}\bigl(\varphi_0^{2}+2|Z_1|^{2}+2|Z_2|^{2}\bigr)+\bar k_{2,2}Z_2^{2}
\nonumber\\
&+3k_{3,0}\bigl(\varphi_0Z_1^{2}+\varphi_0^{2}Z_2+2|Z_1|^{2}Z_2+|Z_2|^{2}Z_2\bigr)+3k_{3,1}\bigl(\varphi_0^{2}Z_1+|Z_1|^{2}Z_1+2|Z_2|^{2}Z_1+2\varphi_0\bar Z_1Z_2\bigr)
\nonumber\\
&+\bar k_{3,1}\bigl(Z_1^{3}+6\varphi_0Z_1Z_2+3\bar Z_1Z_2^{2}\bigr)+k_{3,2}\bigl[\varphi_0^{3}+6\varphi_0\bigl(|Z_1|^{2}+|Z_2|^{2}\bigr)+6\,\mathrm{Re}\bigl(Z_1^{2}\bar Z_2\bigr)\bigr]+3\bar k_{3,2}\bigl(Z_1^{2}Z_2+\varphi_0Z_2^{2}\bigr).
\label{eq:hb2}
\end{align}
\end{subequations}
Equation~\eqref{eq:hb0} is real and Eqs.~\eqref{eq:hb1} and \eqref{eq:hb2} are complex, giving five real equations for $\varphi_0$, $Z_1$ and $Z_2$. We solve them numerically, continuing from $\varphi_p=0$ at $\lambda_{\mathrm{mod}}=0$. The resulting $\varphi_p$ is the orbit behind the comb of Fig.~\ref{fig:PSD_lyapunov} below $U_{\mathrm{mod}}^{(1)}$, and its amplitude $|Z_1|$ grows steadily with $U_{\mathrm{mod}}$.

\subsection{Onset of period doubling}
\label{ssec:onset}

\begin{figure}[t]
\centering
\includegraphics[width=\columnwidth]{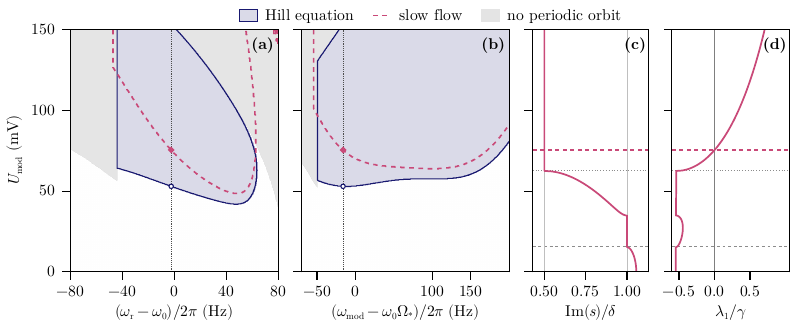}
\caption{Period-doubling lobe of the locked orbit. (a) Lobe versus the detuning $(\omega_\mathrm{r}-\omega_0)/2\pi$ at $\omega_{\mathrm{mod}}/2\pi=\SI{155}{\hertz}$. (b) Lobe versus the modulation offset $(\omega_{\mathrm{mod}}-\omega_0\Omega_*)/2\pi$ at the fitted detuning. Shaded: Floquet multiplier of the Hill equation~\eqref{eq:hill} below $-1$ on the harmonic-balance locked orbit. Dashed: the same criterion for the locked orbit of the full slow flow, Eq.~\eqref{eq:slowA}. Gray: no locked orbit connected to the phase state. Dotted line: operating point, with the Hill onset (circle) and the slow-flow onset (diamond). (c) Imaginary part $\mathrm{Im}(s)/\delta$ of the Floquet exponent of the full slow flow. (d) Largest Floquet exponent of the locked orbit. The pink horizontal line marks $\mu=-1$ at \SI{75.42}{\milli\volt}, where $\lambda_1$ crosses zero.}
\label{fig:hill_lobes}
\end{figure}

In the full slow flow, the locked orbit period-doubles at $U_{\mathrm{mod}}^{(1)}=\SI{75.42}{\milli\volt}$, where a Floquet multiplier of its monodromy matrix~\eqref{eq:monodromy} crosses $-1$ [Eq.~\eqref{eq:flipcondition} and Fig.~\ref{fig:PSD_lyapunov}]. To see why, we look at how a perturbation of the locked orbit evolves, i.e., we linearize Eq.~\eqref{eq:forced} about $\varphi_p$. A perturbation $y=\varphi-\varphi_p$ obeys the Hill equation~\cite{mclachlan1951theory,strogatz2024nonlinear}
\begin{equation}
\ddot y+\gamma\dot y+\Bigl[\omega_f^{2}+\sum_{n\neq0} h_ne^{in\delta\tau}\Bigr]y=0,
\label{eq:hill}
\end{equation}
where $\omega_f^{2}$ and the complex Fourier coefficients $h_n$ (with $h_{-n}=h_n^*$) are the Fourier components of the periodic stiffness $k_1(\tau)+2k_2(\tau)\varphi_p(\tau)+3k_3(\tau)\varphi_p(\tau)^2 = \omega_f^2+\sum_{n\neq0} h_ne^{in\delta\tau}$ obtained by linearizing Eq.~\eqref{eq:forced} around $\varphi_p$. Equation~\eqref{eq:hill} describes a damped oscillator with a periodically modulated stiffness, i.e., a parametric oscillator for the perturbation $y$. Its mean stiffness $\omega_f^{2}$ sets the effective natural frequency of perturbations about the locked orbit. At vanishing modulation ($\lambda_{\mathrm{mod}}\to 0$, where $\varphi_p\to 0$), this frequency reduces to the unmodulated phase-state resonance $\omega_f=\Omega_*$ of Sec.~\ref{sssec:Omegastar} (with $\Omega_*\approx 1.10\delta$ at our operating point). As the modulation amplitude and orbit size grow, the softening nonlinearity lowers $\omega_f$ from $\Omega_*$ toward $\delta/2$. Passing through $\omega_f\approx\delta$ leaves the locked orbit stable, whereas near $\omega_f\approx\delta/2$ the $2\!:\!1$ principal parametric resonance driven by $h_{\pm 1}$ overcomes damping and destabilizes the orbit~\cite{mclachlan1951theory}.

To make this quantitative, we substitute the Floquet ansatz $y=e^{s\tau}\sum_m c_me^{im\delta\tau}$, with $s$ a complex rate as in Sec.~\ref{sssec:Omegastar}, into Eq.~\eqref{eq:hill}, which gives the truncated Hill determinant
\begin{equation}
\begin{aligned}
D_N(s)&=\det[H_{mn}(s)]_{m,n=-N}^{N}=0,\\
H_{mn}(s)&=\bigl[(s+im\delta)(s+\gamma+im\delta)+\omega_f^2\bigr]\delta_{mn}+h_{m-n},\qquad h_0=0.
\end{aligned}
\label{eq:hilldet}
\end{equation}
The converged roots give the Floquet exponents $s_j$ and hence the largest Lyapunov exponent of the locked orbit, $\lambda_1=\max_j\mathrm{Re}(s_j)=T_{\mathrm{mod}}^{-1}\ln\max_j|\mu_j|$. This is the exponent of Eq.~\eqref{eq:lyapunov}, now evaluated on the locked orbit. The instability lobes are the regions where it is positive: perturbations decay outside a lobe and grow inside it.

On the boundary of the lobe in Fig.~\ref{fig:hill_lobes} the critical exponent is $s=i\delta/2$ modulo $i\delta$, the principal resonance anticipated above. The marginal perturbation therefore satisfies $y(\tau+T_{\mathrm{mod}})=-y(\tau)$: it changes sign after one modulation period and repeats after two. Equivalently, its Floquet multiplier is $\mu=-1$, which is the period-doubling condition~\eqref{eq:flipcondition}. A response at $\delta/2$ on top of the locked orbit is exactly what adds the lines at $\omega_\mathrm{r}+(k+1/2)\omega_{\mathrm{mod}}$ in Fig.~\ref{fig:PSD_lyapunov}.

The lobe in Fig.~\ref{fig:hill_lobes} follows the period-doubling onset across detuning (a) and modulation frequency (b). The Hill equation reproduces the shape of the lobe of the full slow flow (dashed) but starts at a lower modulation amplitude: at the operating point it predicts $\SI{53.0}{\milli\volt}$ (circle), against $U_{\mathrm{mod}}^{(1)}=\SI{75.42}{\milli\volt}$ in the full slow flow (diamond). The cubic expansion and the two-harmonic orbit thus capture the mechanism, while the full slow flow sets the threshold quantitatively.

\subsection{The Feigenbaum cascade}
\label{ssec:feigenbaum}

\begin{figure}[t]
\centering
\includegraphics[width=\columnwidth]{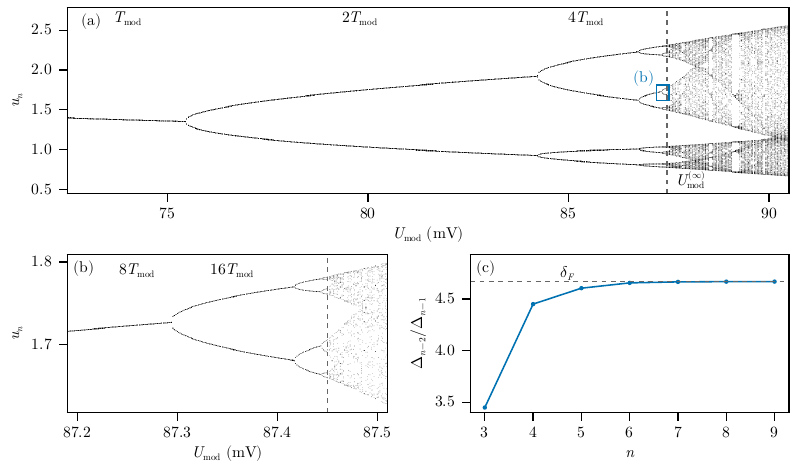}
\caption{Period-doubling cascade of the averaged 2D model. (a) Stroboscopic coordinate $u_n$ versus modulation amplitude $U_{\mathrm{mod}}$. Successive doublings accumulate at $U_{\mathrm{mod}}^{(\infty)}\approx\SI{87.45}{\milli\volt}$ (vertical dashed line), beyond which chaotic bands appear. The blue box marks the region magnified in (b), resolving later doublings on one branch. (c) Successive gap ratios $\Delta_{n-2}/\Delta_{n-1}$ versus doubling index $n$, using the thresholds in Table~\ref{tab:feigenbaum}. The horizontal dashed line marks $\delta_F\simeq4.6692$.}
\label{fig:feigenbaum}
\end{figure}

Past $U_{\mathrm{mod}}^{(1)}$ the period-$2T_{\mathrm{mod}}$ orbit takes over the role of the locked orbit. It is again a stable periodic orbit driven by the modulation, and as $U_{\mathrm{mod}}$ grows it loses stability in the same way, through a Floquet multiplier at $-1$, at $U_{\mathrm{mod}}^{(2)}=\SI{84.18}{\milli\volt}$. Repeating this produces successive period doublings [Fig.~\ref{fig:feigenbaum}(a)], each of which adds lines halfway between the existing ones and makes $\lambda_1$ touch zero in Fig.~\ref{fig:PSD_lyapunov}. An orbit of period $2^kT_{\mathrm{mod}}$ visits $2^k$ distinct points of the stroboscopic map~\eqref{eq:strobo}. Each doubling therefore splits the branches of the stroboscopic coordinate $u_n$, with later splittings resolved in Fig.~\ref{fig:feigenbaum}(b).

We locate the doubling thresholds $U_{\mathrm{mod}}^{(n)}$ by continuing periodic points of $S$ using Newton iteration. For a period-$2^kT_{\mathrm{mod}}$ orbit, we solve $S^{2^k}(\mathbf{x})=\mathbf{x}$ and locate the crossing of a Floquet multiplier through $-1$ using Eq.~\eqref{eq:flipcondition} over $2^k$ modulation periods. The intervals $\Delta_n=U_{\mathrm{mod}}^{(n+1)}-U_{\mathrm{mod}}^{(n)}$ shrink along the cascade. Feigenbaum scaling predicts~\cite{Feigenbaum1978,strogatz2024nonlinear}
\begin{equation}
\lim_{n\to\infty}\frac{\Delta_{n-1}}{\Delta_n}=\delta_F\simeq4.6692.
\label{eq:feigenbaum}
\end{equation}

We resolve nine successive doublings (Table~\ref{tab:feigenbaum}). The gap ratios approach $\delta_F$ [Fig.~\ref{fig:feigenbaum}(c)], reaching $4.669068$ for the last resolved ratio, thus showing Feigenbaum scaling. Extrapolating the remaining geometric tail gives $U_{\mathrm{mod}}^{(\infty)}\approx\SI{87.4503}{\milli\volt}$, the accumulation point marked in Fig.~\ref{fig:PSD_lyapunov}. 

At $U_{\mathrm{mod}}^{(\infty)}$ the period has diverged, and beyond it $\lambda_1>0$ and the motion becomes chaotic (Fig.~\ref{fig:PSD_lyapunov}). Note that the phase states remain uncoupled, and, by the $\mathbb Z_2$ symmetry, the same doublings occur at the same thresholds on the partner orbit about $-A_*$. The cascade therefore ends in two coexisting chaotic attractors, one per phase state. At larger drive, these two attractors can merge, which we study in Sec.~\ref{sec:chaos}.

\begin{table}[h!]
\centering
\begin{tabular}{c|c|c}
\hline
$n$ & $U_{\mathrm{mod}}^{(n)}$ (mV) & $\Delta_{n-2}/\Delta_{n-1}$ \\
\hline
1 & 75.424105 & --- \\
2 & 84.181894 & --- \\
3 & 86.721834 & 3.448030 \\
4 & 87.292488 & 4.450929 \\
5 & 87.416403 & 4.605229 \\
6 & 87.443013 & 4.656643 \\
7 & 87.448716 & 4.666319 \\
8 & 87.449937 & 4.668606 \\
9 & 87.450199 & 4.669068 \\
\hline
\end{tabular}
\caption{Computed period-doubling thresholds. With $\Delta_n=U_{\mathrm{mod}}^{(n+1)}-U_{\mathrm{mod}}^{(n)}$, the gap ratios approach $\delta_F\simeq4.66920$, and a geometric extrapolation yields $U_{\mathrm{mod}}^{(\infty)}\approx\SI{87.4503}{\milli\volt}$.}
\label{tab:feigenbaum}
\end{table}

\section{Twin chaotic attractors and the merging crisis}
\label{sec:chaos}

Section~\ref{sec:flip} ended at $U_{\mathrm{mod}}^{(\infty)}$ with two coexisting chaotic attractors, one per phase state. Two landmarks of the sweep in Fig.~\ref{fig:PSD_lyapunov} remain. Beyond $U_{\mathrm{mod}}^{(\infty)}$ the lines broaden into a continuum and $\lambda_1>0$, yet a sharp line at zero detuning survives. At $U_{\mathrm{mod}}^*=\SI{104.63}{\milli\volt}$ the attractors merge while $\lambda_1$ keeps growing smoothly. The line weakens as switching becomes frequent on the PSD observation time. In this section, we explain both. We first show how the slow flow sustains chaos on each attractor while keeping the two apart (Sec.~\ref{ssec:twin}). We then show how the attractors merge at $U_{\mathrm{mod}}^*$, which turns the deterministic motion into switching between the phase states (Sec.~\ref{ssec:crisis_context}).

\subsection{Stretching and confinement on each attractor}
\label{ssec:twin}

At the Feigenbaum accumulation point $U_{\mathrm{mod}}^{(\infty)}$ the period diverges, making the motion aperiodic while $\lambda_1$ is still zero. Beyond $U_{\mathrm{mod}}^{(\infty)}$, sustaining deterministic chaos ($\lambda_1>0$) requires two physical ingredients: exponential stretching of nearby trajectories and global confinement that folds them back onto a bounded set. Both follow directly from the interplay of the parametric pump, the Kerr nonlinearity, and damping in the slow flow~\eqref{eq:polar}.

To see how stretching arises, we linearize Eq.~\eqref{eq:polar} around a trajectory with $R>0$ in terms of the relative amplitude perturbation $\delta R/R$ and the phase perturbation $\delta\phi$:
\begin{equation}
\frac{d}{d\tau}\frac{\delta R}{R}=-\frac{\tilde\lambda}{2}\cos(2\phi)\,\delta\phi,
\qquad
\delta\dot\phi=-2\kappa R^2\,\frac{\delta R}{R}+\frac{\tilde\lambda}{2}\sin(2\phi)\,\delta\phi.
\label{eq:chaos_feedback}
\end{equation}
Here the Kerr nonlinearity converts amplitude differences into phase differences, while the phase-dependent parametric gain converts phase differences back into amplitude differences. Writing $(\delta R,R\delta\phi)=d(\cos\vartheta,\sin\vartheta)$, where $d=|\delta A|$ is the separation between nearby states and $\vartheta$ is the angle relative to the radial direction, yields the instantaneous growth rate
\begin{equation}
\frac{\dot d}{d}
=-\frac\gamma2
-\frac{\tilde\lambda}{4}\sin(2\phi+2\vartheta)
-\kappa R^2\sin(2\vartheta).
\label{eq:chaos_growth}
\end{equation}
Along a trajectory, the time average of $\dot d/d$ gives the largest Lyapunov exponent $\lambda_1$ [Eq.~\eqref{eq:lyapunov}]. The parametric pump stretches perturbations along one quadrature and squeezes them along the orthogonal one, while the Kerr term acts as a shear flow because states of larger amplitude precess faster [Eq.~\eqref{eq:polar}]. Shear alone tilts perturbations toward the phase direction ($\sin 2\vartheta \to 0$) and produces only linear separation, but together with the precession of $\phi$ it continually rotates perturbations relative to the stretching axis of the pump. When this combined pump-and-shear stretching outweighs the damping $-\gamma/2$ on average, $\lambda_1$ becomes positive.

Global confinement is provided by the same Kerr nonlinearity through the rotating-frame energy balance. Defining the rotating-frame Hamiltonian
\begin{equation}
H=\Delta R^2+\frac\kappa2 R^4+\frac{\tilde\lambda}{4} R^2\cos(2\phi),
\label{eq:chaos_confinement_H}
\end{equation}
which generates the undamped part of Eq.~\eqref{eq:polar} via $\dot\phi=-\partial H/\partial(R^2)$ and $\tfrac{d}{d\tau}R^2=\partial H/\partial\phi$, we evaluate its evolution under damping and modulation directly from Eq.~\eqref{eq:polar}:
\begin{equation}
\dot H+\gamma H
=-\frac{\gamma\kappa}{2}R^4
+\frac{\dot{\tilde\lambda}}{4}R^2\cos(2\phi)
\le\frac{(\lambda_{\mathrm{mod}}\delta)^2}{32\gamma\kappa},
\label{eq:chaos_confinement}
\end{equation}
for $\kappa>0$. Because the modulation injects energy at most quadratically in $R$ while damping dissipates the quartic Kerr energy as $-\frac{\gamma\kappa}{2}R^4$, $H$ (and thus $R$) remains bounded at long times, with $H\le(\lambda_{\mathrm{mod}}\delta)^2/(32\gamma^2\kappa)$. Pump-and-shear stretching combined with this Kerr confinement folds trajectories onto a bounded strange attractor with $D_{\mathrm{KY}}\approx1.1$ [Fig.~\ref{fig:PSD_lyapunov}(c)], interrupted by periodic windows with $\lambda_1<0$~\cite{Metropolis1973,Yorke1985}.

Neither stretching nor confinement carries a trajectory from one phase state to the other. By the $\mathbb Z_2$ symmetry, $S(-\mathbf x)=-S(\mathbf x)$, the chaotic attractor $\mathcal A_+$ around $A_*$ coexists with an identical partner $\mathcal A_-=-\mathcal A_+$ around $-A_*$. A trajectory on $\mathcal A_+$ stays confined to its own half of phase space and retains a nonzero mean quadrature, which produces the sharp zero-detuning line visible in the chaotic continuum below $U_{\mathrm{mod}}^*$ [Fig.~\ref{fig:PSD_lyapunov}(a)].

\subsection{Homoclinic tangles and the merging crisis}
\label{ssec:crisis_context}

\begin{figure}[t]
\centering
\includegraphics[width=\columnwidth]{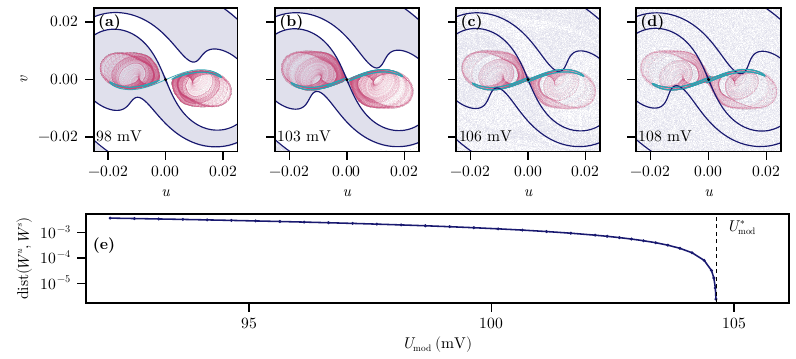}
\caption{Manifolds, basins, and attractor merging. (a--d) Increasing modulation amplitude $U_{\mathrm{mod}}$, indicated inside each panel. Shading marks the initial states that lie, $n$ modulation periods later, on the side of the line through the saddle along $\mathbf e_s$ that holds the phase state at $u<0$. In (a,b), with $n=400$, these are the basins of the two attractors before merging. In (c,d), with $n=30$, the attractors have merged and the shading forms a fine speckle (Sec.~\ref{ssec:switch_stats}). Pink points show the continuous-time motion projected onto $(u,v)$; both symmetry-related responses are shown before merging. Dark blue and teal curves show the stable and unstable manifolds of the origin (black dot), sampled at modulation phase $\delta\tau=0$ modulo $2\pi$; the shading refers to that same phase. (e) Distance $\operatorname{dist}(W^u,W^s)$ between the returning branch of the unstable manifold and the stable manifold, approaching zero at $U_{\mathrm{mod}}^*\approx\SI{104.633}{\milli\volt}$ (dashed vertical line).}
\label{fig:crisis_geometry}
\end{figure}

The two chaotic attractors can merge as the modulation strength increases. Above $U_{\mathrm{mod}}^*$, trajectories rotate around one phase state, cross over to the other at irregular times, and dwell there, so the long-time mean response vanishes and the $\mathbb Z_2$ symmetry is restored. In phase space, the twin attractors $\mathcal A_\pm$ [Fig.~\ref{fig:crisis_geometry}(a,b)] give way to one symmetric attractor [Fig.~\ref{fig:crisis_geometry}(c,d)]. Such a collision of chaotic attractors into a single attractor is known as an attractor-merging crisis~\cite{Grebogi1982,Grebogi1983,Kitano1984,ChossatGolubitsky1988}. The experiment shows the same single attractor around both phase states [Fig.~2(d) of the main text] and the same disappearance of the zero-detuning line [Fig.~\ref{sFigPSDplusBif}(a)].

We describe the motion with the stroboscopic map $S$ [Eq.~\eqref{eq:strobo}]. Below $U_{\mathrm{mod}}^*$, every initial state ends on one of the two attractors. The set of initial states leading to $\mathcal A_\pm$ is its basin of attraction,
\begin{equation}
\mathcal B_\pm=\bigl\{\mathbf x:\ S^n(\mathbf x)\to\mathcal A_\pm\ \text{as}\ n\to\infty\bigr\},
\label{eq:basins}
\end{equation}
i.e., the set of states from which the resonator settles near the phase state $\pm$ [Fig.~\ref{fig:crisis_geometry}(a,b), shaded and white]. The boundary between the basins is organized by the origin $A=0$, i.e., the resonator at rest. Equation~\eqref{eq:slowA} admits $A=0$ at all times, so the origin is a fixed point of $S$. Above the parametric threshold [Eq.~\eqref{eq:threshold}] it is a saddle (Sec.~\ref{sssec:phasestate}): its monodromy matrix $M_0$ [Eq.~\eqref{eq:monodromy} with $\mathbf x_p=0$ and $T=T_{\mathrm{mod}}$] has two real eigenvalues,
\begin{equation}
M_0\,\mathbf e_{u,s}=\mu_{u,s}\,\mathbf e_{u,s},
\qquad
\mu_u\mu_s=\det M_0=e^{-\gamma T_{\mathrm{mod}}},
\label{eq:saddle}
\end{equation}
with $\mu_u\approx8.27>1>\mu_s\approx3.95\times10^{-3}$, where the product follows from $\operatorname{tr}J=-\gamma$. A small response along $\mathbf e_u$ is parametrically amplified by $\mu_u$ per modulation period, whereas one along $\mathbf e_s$ decays by $\mu_s$. Away from the origin, these two directions continue as curves in phase space, the stable and unstable manifolds $W^s(0)$ and $W^u(0)$ of the saddle [Fig.~\ref{fig:crisis_geometry}(a,b), dark blue and teal]~\cite{Guckenheimer_Holmes,Wiggins1990,Ott2002}. $W^s(0)$ collects the states that converge to the saddle. It forms the boundary between the basins, which we call the separatrix~\cite{McDonald1985,grebogi1987chaos}. Conversely, $W^u(0)$ collects the states the resonator passes through after leaving the saddle, i.e., when its oscillation builds up from rest. It leaves the saddle in two opposite directions, which correspond to the two phases the growing response can pick. Each of these two branches winds out into one basin and accumulates on the attractor there, so each attractor lies along one branch of $W^u(0)$. As long as a branch stays on its own side of the separatrix, so does its attractor, and a state on it keeps its phase at all times.

Increasing $U_{\mathrm{mod}}$ bends $W^u(0)$ back toward $W^s(0)$. A state leaving the saddle along the branch of $W^u(0)$ that enters $\mathcal B_+$ circles the phase state and returns close to the origin, where it misses the separatrix by a distance $\operatorname{dist}(W^u,W^s)$. This distance shrinks with $U_{\mathrm{mod}}$ and vanishes at $U_{\mathrm{mod}}^*\approx\SI{104.633}{\milli\volt}$ [Fig.~\ref{fig:crisis_geometry}(e)], where the two manifolds touch. At the contact, a trajectory leaves the saddle, loops once around the phase state, and converges back to it. Such an orbit is called homoclinic, and the contact a homoclinic tangency~\cite{Guckenheimer_Holmes,Ott2002}. Since the attractor $\mathcal A_+$ lies along this branch of $W^u(0)$, at $U_{\mathrm{mod}}^*$ it reaches the separatrix and, along it, the saddle. This collision of a chaotic attractor with an unstable state on its basin boundary is the crisis defined in the main text~\cite{Grebogi1982,Grebogi1983}, and by symmetry $\mathcal A_-$ undergoes it at the same $U_{\mathrm{mod}}^*$, so the two attractors meet at the saddle.

Above $U_{\mathrm{mod}}^*$, $W^u(0)$ crosses $W^s(0)$, a configuration known as a homoclinic tangle [Fig.~\ref{fig:crisis_geometry}(c,d)]. Such a tangle is the classical origin of chaotic motion, since it implies a set of orbits on which the motion depends sensitively on the initial state~\cite{Smale1967,Guckenheimer_Holmes,Holmes1980}. Here, the motion within each lobe is already chaotic below $U_{\mathrm{mod}}^*$ through the period-doubling cascade (Sec.~\ref{ssec:feigenbaum}), and the tangle of the origin adds the irregular switching between the lobes. Part of $W^u(0)$, and hence of the attractor, now lies beyond the separatrix. A state that arrives there follows $W^s(0)$ toward the saddle and rebuilds along the other branch of $W^u(0)$, i.e., with the opposite phase.

The two lobes thus form a single symmetric attractor, on which the resonator switches between the phase states at irregular times without any noise, i.e., crisis-induced intermittency~\cite{Grebogi1983,grebogi1987critical,Ikezi1983}. The part of the attractor beyond the separatrix vanishes at the tangency, so the mean time $\langle t\rangle$ between switches diverges as $\langle t\rangle\propto(U_{\mathrm{mod}}-U_{\mathrm{mod}}^*)^{-\gamma_c}$. In the limit $U_{\mathrm{mod}}\to U_{\mathrm{mod}}^*$, Grebogi et al.\ predict $\gamma_c=\ln\mu_s/\bigl[2\ln(\mu_u\mu_s)\bigr]\approx0.809$ for a homoclinic tangency of a two-dimensional map from the multipliers of the saddle~\cite{grebogi1987critical}.

\section{Noise-activated and crisis-induced switching}
\label{sec:switching}

We now consider the force noise $\xi(t)$ of Eq.~\eqref{eq:eom}, with $\langle\xi(t)\xi(t')\rangle=2D\,\delta(t-t')$. After averaging over the fast carrier oscillation, Eq.~\eqref{eq:slowA} acquires the complex noise term $\tfrac{\sigma}{2}\eta$ of the main text, with $\eta\equiv -i\xi e^{-i\omega_\mathrm{r} t}/\sqrt{D\omega_0}$ and $\sigma^2\equiv D|\beta|/(\omega_\mathrm{r}^2\omega_0^3)$~\cite{Dykman_1998}. Writing $A=(u+iv)/2$ and $\eta=\eta_u+i\eta_v$, the factor of $1/2$ cancels and the slow flow in the dimensionless quadratures $\mathbf x=(u,v)$ becomes
\begin{equation}
\dot{\mathbf x}=\mathbf f(\mathbf x,\tau)+\sigma\boldsymbol\eta(\tau),\qquad
\bigl\langle\eta_i(\tau)\,\eta_j(\tau')\bigr\rangle=\delta_{ij}\,\delta(\tau-\tau'),
\label{eq:langevin}
\end{equation}
with $\boldsymbol\eta=(\eta_u,\eta_v)$. A path $\mathbf x(\tau)$ of Eq.~\eqref{eq:langevin} has a probability density proportional to $e^{-S_{\mathrm{FW}}[\mathbf x]/\sigma^2}$, with the Freidlin--Wentzell action~\cite{FreidlinWentzell2012,GrafkeVandenEijnden2019}
\begin{equation}
S_{\mathrm{FW}}[\mathbf x]=\frac12\int\mathrm d\tau\,\bigl|\dot{\mathbf x}-\mathbf f(\mathbf x,\tau)\bigr|^2.
\label{eq:action}
\end{equation}
The action measures how far the velocity $\dot{\mathbf x}$ of the path deviates from the drift $\mathbf f$, and it vanishes for the deterministic dynamics $\dot{\mathbf x}=\mathbf f$.

To switch, the state must cross the boundary between the two basins. In the stroboscopic picture, this boundary is the separatrix $W^s(0)$ (Sec.~\ref{ssec:crisis_context}), and at other modulation phases it is the corresponding curve through the origin. A state on the boundary is carried by the deterministic dynamics to the saddle at the origin, at zero action and whatever the phase. The saddle is therefore never more costly to reach than any other point of the boundary. For weak noise, the switching rate $W$ of the main text is thus controlled by the least action $\min S_{\mathrm{FW}}$ of a path from the attractor to the saddle, $W\propto e^{-\min S_{\mathrm{FW}}/\sigma^2}$~\cite{Dykman_1998,Lehmann2000}. The path that attains this minimum, the most probable escape path, is called the instanton~\cite{Dykman1992}.

Three kinds of switching follow, which differ in what carries the state across the boundary. In noise-activated switching, the attractor keeps a finite distance from the boundary, and a rare fluctuation along the instanton is required, which gives the exponential law above. (ii) In a noise-induced crisis, the attractor lies so close to the boundary that typical fluctuations bridge the gap. The two attractors then merge in effect below $U_{\mathrm{mod}}^*$, and the exponential law fails~\cite{Sommerer1991theory,Sommerer1991experiment}. (iii) In crisis-induced switching, above $U_{\mathrm{mod}}^*$, the chaotic motion on the merged attractor crosses without any noise (Sec.~\ref{ssec:crisis_context}). We first define $\min S_{\mathrm{FW}}$ for a chaotic attractor (Sec.~\ref{ssec:min_action}). We then treat the crossover from (i) to (ii) (Sec.~\ref{ssec:switch_rates}) and compare (i) with (iii) (Sec.~\ref{ssec:switch_stats}).

\subsection{Minimum action from a chaotic attractor}
\label{ssec:min_action}

For a fixed point or a locked orbit, the instanton leads from that state to the saddle. In the main text, the resonator instead escapes from the chaotic attractor $\mathcal A_+$, which is not a single state. The dynamics, however, brings the state arbitrarily close to every point of $\mathcal A_+$, and it does so at zero action [Eq.~\eqref{eq:action}]. All points of the attractor are therefore equivalent starting points, so in the weak-noise limit ($\sigma\to0$) the switching rate $W\propto e^{-\min S_{\mathrm{FW}}/\sigma^2}$ is governed by the minimum action over all starting points $\mathbf x_0\in\mathcal A_+$~\cite{FreidlinWentzell2012,Khovanov2000,kraut2004escaping,tel2010quasipotential},
\begin{equation}
\min S_{\mathrm{FW}}=\min_{\mathbf x_0\in\mathcal A_+}\ \min_{\mathbf x:\,\mathbf x_0\to0}S_{\mathrm{FW}}[\mathbf x],
\label{eq:action_attractor}
\end{equation}
where the inner minimum runs over the paths of any duration that lead from $\mathbf x_0$ to the saddle. The instanton thus follows the attractor at no cost until it reaches the point from which the saddle is cheapest to reach, and only then departs from it.

We evaluate Eq.~\eqref{eq:action_attractor} with the minimum action method~\cite{E2004} at fixed times, since $\mathbf f$ depends on $\tau$. For the initial paths we rely on CriticalTransitions.jl~\cite{CriticalTransitions_jl} for a locked orbit and on switching trajectories of Eq.~\eqref{eq:langevin} at weak noise for $\mathcal A_+$. Each path begins with 24 modulation periods of deterministic dynamics on $\mathcal A_+$, so that the minimization selects the point of departure itself.

\subsection{Switching rates below the crisis}
\label{ssec:switch_rates}

\begin{figure}[t]
\centering
\includegraphics[width=\columnwidth]{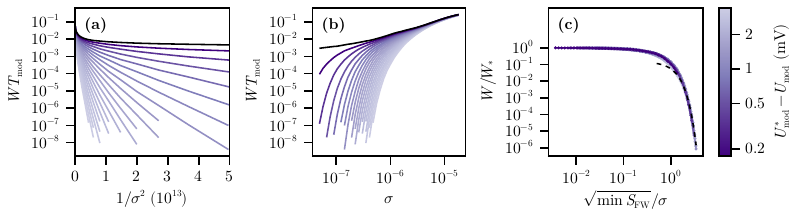}
\caption{Noise-induced switching below the merging crisis. (a) Switching probability per modulation period $WT_{\mathrm{mod}}$ on a logarithmic scale against $1/\sigma^2$ for 20 values of $U_{\mathrm{mod}}$ below $U_{\mathrm{mod}}^*$ (color) and at $U_{\mathrm{mod}}^*$ (black), from trajectories of Eq.~\eqref{eq:langevin} with at least 100 switches per point. The axis is cut at $1/\sigma^2=5\times10^{13}$. (b) The rates of (a) against the noise strength $\sigma$. (c) The rates of (a) divided by the rate $W_*$ at $U_{\mathrm{mod}}^*$ at the same $\sigma$, against $\sqrt{\min S_{\mathrm{FW}}}/\sigma$, with $\min S_{\mathrm{FW}}$ from Eq.~\eqref{eq:action_attractor}. Dashed line: $e^{-\min S_{\mathrm{FW}}/\sigma^2}$ times a constant.}
\label{fig:switching_crossover}
\end{figure}

The exponential law $W\propto e^{-\min S_{\mathrm{FW}}/\sigma^2}$ requires $\sigma^2\ll\min S_{\mathrm{FW}}$, and $\min S_{\mathrm{FW}}$ vanishes at the merging crisis, where $\mathcal A_+$ touches $W^s(0)$ (Sec.~\ref{ssec:crisis_context}). To show the effect of noise, we simulate trajectories of Eq.~\eqref{eq:langevin} for 20 values of $U_{\mathrm{mod}}$ below $U_{\mathrm{mod}}^*$ and at $U_{\mathrm{mod}}^*$ itself as a function of the noise strength $\sigma$, and count switches between the two basins to obtain the switching probability per modulation period $WT_{\mathrm{mod}}$ [Fig.~\ref{fig:switching_crossover}(a,b)].

Each rate shows two regimes [Fig.~\ref{fig:switching_crossover}(b), colored lines]. At weak noise, it drops steeply as $\sigma$ is reduced, as the exponential law demands. On a logarithmic scale against $1/\sigma^2$, the rates accordingly approach straight lines, which flatten toward $U_{\mathrm{mod}}^*$ as $\min S_{\mathrm{FW}}$ vanishes [Fig.~\ref{fig:switching_crossover}(a)]. At strong noise, it instead joins the rate $W_*(\sigma)$ at $U_{\mathrm{mod}}^*$ [black line], which depends on $\sigma$ far more weakly. This is the noise-induced crisis (ii). The crossover between the two regimes moves to weaker noise as $U_{\mathrm{mod}}$ approaches $U_{\mathrm{mod}}^*$ [light to dark], since the gap closes and $\min S_{\mathrm{FW}}\propto(U_{\mathrm{mod}}^*-U_{\mathrm{mod}})^2$ to within a few percent.

Divided by $W_*$ and plotted against $\sqrt{\min S_{\mathrm{FW}}}/\sigma$, the rates at all $U_{\mathrm{mod}}$ fall onto a single curve [Fig.~\ref{fig:switching_crossover}(c)],
\begin{equation}
W=W_*(\sigma)\,g\bigl(\sqrt{\min S_{\mathrm{FW}}}/\sigma\bigr),
\label{eq:crossover}
\end{equation}
where $g\to1$ for small argument and $g\propto e^{-\min S_{\mathrm{FW}}/\sigma^2}$ for large argument [dashed line]. This is the scaling form of the noise-induced crisis (ii)~\cite{Sommerer1991theory,Sommerer1991experiment}, with $\sqrt{\min S_{\mathrm{FW}}}\propto U_{\mathrm{mod}}^*-U_{\mathrm{mod}}$ as the distance from the crisis. The exponential law is thus recovered only for $\sqrt{\min S_{\mathrm{FW}}}/\sigma\gtrsim1$, a range of noise strengths that shrinks to zero at $U_{\mathrm{mod}}^*$.

\subsection{Comparison of noise-activated and crisis-induced switching}
\label{ssec:switch_stats}

\begin{figure}[t]
\centering
\includegraphics[width=\columnwidth]{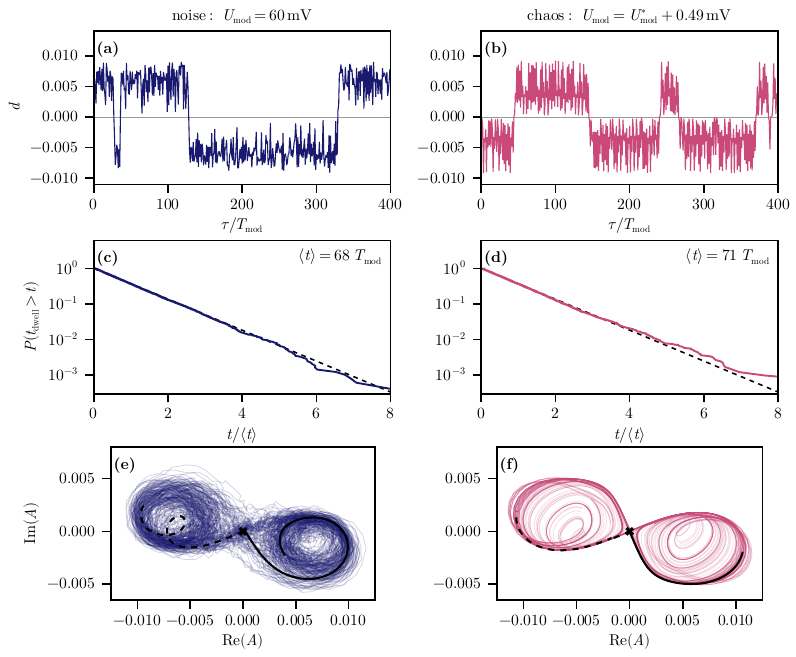}
\caption{Noise-activated and crisis-induced switching. Left (blue): $U_{\mathrm{mod}}=\SI{60}{\milli\volt}$, $\sigma=1.3\times10^{-5}$. Right (pink): $U_{\mathrm{mod}}=U_{\mathrm{mod}}^*+\SI{0.49}{\milli\volt}$, $\sigma=0$. (a,b) Signed distance $d$ of the stroboscopic state from the tangent to the separatrix at the saddle, over 400 modulation periods. (c,d) Fraction of dwell times longer than $t$, $P(t_{\mathrm{dwell}}>t)$, with $e^{-t/\langle t\rangle}$ (black dashed). (e,f) Sixty escapes in the complex plane of $A$, each within $\pm4T_{\mathrm{mod}}$ of its closest approach to the saddle (cross). The instanton (e) and the homoclinic orbit at $U_{\mathrm{mod}}^*$ (f) approach the saddle along the black solid lines and leave it along the black dashed lines.}
\label{fig:switching_comparison}
\end{figure}

Above $U_{\mathrm{mod}}^*$, the resonator switches without any noise, since part of the single symmetric attractor lies beyond $W^s(0)$ (Sec.~\ref{ssec:crisis_context}). We compare this crisis-induced switching (iii) with the noise-activated one (i) in two limits [Fig.~\ref{fig:switching_comparison}]. For (i), we take $U_{\mathrm{mod}}=\SI{60}{\milli\volt}$, below the first period doubling at $U_{\mathrm{mod}}^{(1)}$, where noise drives the resonator between the two locked orbits [blue], as it does between the phase states of an unmodulated parametric oscillator~\cite{lapidus,Chan_2007,margiani2021fluctuating}. For (iii), we take $U_{\mathrm{mod}}=U_{\mathrm{mod}}^*+\SI{0.49}{\milli\volt}$ and $\sigma=0$ [pink]. We choose $\sigma$ in (i) such that both limits switch at nearly the same rate. This gives $\min S_{\mathrm{FW}}/\sigma^2=2.1$, at the edge of the weak-noise regime.

Both limits produce a random telegraph signal: the distance $d$ stays on one side of the separatrix for many periods and jumps to the other at irregular times [Fig.~\ref{fig:switching_comparison}(a,b)].

The dwell time $t_{\mathrm{dwell}}$ is the time between two successive switches, and its mean is $\langle t\rangle=1/W$. The fraction of dwells longer than $t$, $P(t_{\mathrm{dwell}}>t)$, follows $e^{-t/\langle t\rangle}$ over about two decades in both limits [Fig.~\ref{fig:switching_comparison}(c,d), dashed]. This law holds whenever the state forgets its last switch long before the next one. Successive periods are then independent trials, each with the switching probability $WT_{\mathrm{mod}}$, and the state stays on one side for $n$ periods with probability $(1-WT_{\mathrm{mod}})^n\approx e^{-nWT_{\mathrm{mod}}}$, which is $e^{-t/\langle t\rangle}$ at $t=nT_{\mathrm{mod}}$~\cite{Hanggi_1990,Jung1993175}.

The two limits reach the same statistics by different means. With noise, the state relaxes onto the locked orbit after each switch, and in every period the noise gives it a small chance to reach the saddle. Without noise, the state after one period is fixed by the present one. The state then switches exactly when it lies on the part of the attractor beyond $W^s(0)$, and $WT_{\mathrm{mod}}$ is the fraction of periods it spends there. The trials are nonetheless independent, since the chaotic motion erases the memory of the last switch: the phase state that the resonator occupies $n$ periods later depends on its initial state as a fine speckle [Fig.~\ref{fig:crisis_geometry}(c,d)].

The escapes of both limits pass through the neighborhood of the saddle and leave close to $W^u(0)$ on the other side [Fig.~\ref{fig:switching_comparison}(e,f), thin lines and cross]. Aligned in time at their closest approach to the saddle, the escapes of each limit concentrate around one path. With noise, this path is the instanton of Sec.~\ref{ssec:min_action} [Fig.~\ref{fig:switching_comparison}(e), black solid]. Past the saddle, the force that the noise must supply vanishes~\cite{LuchinskyMcClintock1997,Dykman_1998}, and the path relaxes along $W^u(0)$ to the other locked orbit at no cost [black dashed]~\cite{Khovanov2000}. Without noise, the part of the attractor beyond $W^s(0)$ shrinks onto the point where $W^u(0)$ first touches $W^s(0)$ as $U_{\mathrm{mod}}$ approaches $U_{\mathrm{mod}}^*$, and every switching trajectory follows the homoclinic orbit through this point (Sec.~\ref{ssec:crisis_context}). Its returning part brings the state to the saddle [Fig.~\ref{fig:switching_comparison}(f), black solid], and the mirror image of its departing part carries it away with the opposite phase [black dashed].

The instanton and the homoclinic orbit nearly coincide, although they belong to $U_{\mathrm{mod}}=\SI{60}{\milli\volt}$ and to $U_{\mathrm{mod}}^*$ [Fig.~\ref{fig:switching_comparison}(e,f), black lines]. Both approaches are the last loop around the phase state before the saddle, which the modulation closes onto the saddle at $U_{\mathrm{mod}}^*$ and the noise at \SI{60}{\milli\volt}. The approach is thus set by the saddle and its manifolds, and not by the attractor that the state leaves. Hence, we expect the same approach for the escapes from the chaotic attractors below $U_{\mathrm{mod}}^*$.

\end{document}

%% file: main.bbl
\providecommand{\noopsort}[1]{}\providecommand{\singleletter}[1]{#1}%